\documentclass[
    aip,
    jcp,
    reprint,
]{revtex4-2}

\usepackage{algorithm}
\usepackage{algpseudocode}
\usepackage{amsmath,amssymb}
\usepackage{xcolor}
\usepackage{caption}
\usepackage{multirow}
\usepackage{makecell}

\usepackage{graphicx}
\usepackage{amsmath}
\usepackage{amssymb}
\usepackage{bm}

\usepackage[
    colorlinks=true,
    linkcolor=blue,
    citecolor=blue,
    urlcolor=blue
]{hyperref}

\usepackage[capitalise]{cleveref}
\usepackage[utf8]{inputenc}
\usepackage[T1]{fontenc}
\usepackage{mathptmx}
\usepackage{etoolbox}
\usepackage{textcomp}
\usepackage{array}

\algrenewcommand{\algorithmicrequire}{\textbf{Input:}}

\begin{document}

\title{Fast All-Electron Periodic Exact Exchange via Dual-Grid Tensor Hypercontraction}

\author{Hieu Q. Dinh}

\author{Anton Z. Ni}

\author{Jinghong Zhang} 

\author{Meng-Fu Chen} 

\author{Joonho Lee}
\email{joonholee@g.harvard.edu}
\affiliation{Department of Chemistry and Chemical Biology, Harvard University, Cambridge, MA, USA}
\date{\today}

\begin{abstract}
We develop an efficient algorithm for evaluating periodic exact exchange using dual-grid tensor hypercontraction (THC) with density fitting (DF).
The algorithm scales linearly with the number of $\mathbf k$-points and supports all-electron calculations with conventional Gaussian molecular basis sets.
Using this framework, we assess the performance of modern range-separated hybrid functionals ($\omega$B97X-V, $\omega$B97M-V, and COACH) for simple bulk materials spanning a wide range of band gaps.
We show that scaling the long-range exact exchange by the inverse dielectric constant can significantly reduce band-gap overestimation.
We also investigate the interlayer binding energy for several transition metal dichalcogenides using these range-separated hybrid functionals and found that three-body dispersion interactions play an essential role in this application.
Lastly, we showcase hybrid DFT band-gap calculations for a recently reported layered perovskite heterostructure, with 136 atoms and 2652 basis functions per unit cell and up to a 3$\times$3$\times$2 $\mathbf k$-mesh.
Our work lays the foundation for assessing and developing hybrid functionals for practical condensed-phase applications.

\end{abstract}

\maketitle

\section{Introduction}

Kohn–Sham density functional theory (KS-DFT) is the workhorse of electronic structure theory for molecules and materials owing to its balance between accuracy and computational cost. \cite{perdew2001jacob} 
Hybrid functionals, which incorporate a fraction of Hartree–Fock exact exchange, \cite{becke1993density} are widely used in molecular quantum chemistry and have played a central role in modern density functional development.\cite{mardirossian2017thirty}
Including exact exchange can reduce self-interaction errors and improve accuracy relative to semilocal functionals. \cite{perdew1981self,betzinger2010hybrid}
In condensed-phase simulations, however, semilocal approximations remain more common because the high cost of periodic exact exchange in the plane-wave (PW) basis, the dominant choice in condensed-phase applications, limits routine use of hybrid functionals.
Furthermore, PW calculations commonly use pseudopotentials to avoid the computational expense of explicitly describing core orbitals.

Atom-centered Gaussian-type orbitals (GTOs), which have been developed extensively for molecular quantum chemistry, offer an alternative to PWs for periodic calculations. 
GTO basis sets allow systematic convergence toward the complete-basis-set limit and naturally accommodate all-electron calculations. 
Their spatial locality enables efficient screening for fast exact exchange calculations, and many methods developed for molecular systems can be adapted to periodic boundary conditions.
However, GTO basis sets exhibit near-linear dependencies \cite{lee2021approaching, robinson2025condensed} that require careful treatment to ensure numerically stable SCF calculations.
This issue has also motivated reoptimizing commonly used molecular GTO basis sets for solid-state applications. \cite{vandevondele2007gaussian,peintinger2013consistent,ye2022correlation}

Using atom-centered basis functions, the exact exchange with Brillouin zone sampling reads, 
\begin{equation} \label{eq: exact exchange definition}
    K_{\mu\nu}^{\mathbf{k}}
    = \sum_{\mathbf{q}} \sum_{\lambda\sigma}
    \bigl( \mu^{-\mathbf{k}} \lambda^{\mathbf{k}+\mathbf{q}}
    \mid \sigma^{-(\mathbf{k}+\mathbf{q})} \nu^{\mathbf{k}} \bigr)
    P_{\lambda\sigma}^{\mathbf{k}+\mathbf{q}} .
\end{equation}
where $P_{\lambda \sigma}^{\mathbf{k} + \mathbf{q}}$ is the one-particle reduced density matrix. 
At a finite $\mathbf k$-point mesh, the long-range Coulomb kernel diverges, and various strategies, including Ewald summation~\cite{sun2023exact, saunders1992electrostatic}, the minimum image convention~\cite{tymczak2005linear}, or a truncated Coulomb potential \cite{guidon2009robust, spencer2008efficient}, have been proposed to address this issue.
Direct construction of the exact exchange matrix without any sparsity consideration scales as $\mathcal{O}(N^4   N_k^2)$, where $N$ is the number of basis functions and $N_k$ is the number of $\mathbf k$-points, making it the computational bottleneck in self-consistent field (SCF) calculations.
Further, hybrid functionals with long-range exact exchange exhibit larger finite-size errors and hence slower $\mathbf k$-point convergence than semilocal functionals, requiring denser meshes to reliably obtain converged bulk properties.
The combination of $\mathcal O(N_k^2)$ scaling and the need for a dense $\mathbf k$-mesh due to finite-size effects makes the application of exact exchange in solids challenging.

Numerous algorithms have been developed to reduce the computational cost of periodic exact exchange.
Integral-direct approaches, which exploit the locality of basis functions to efficiently screen four-center electron-repulsion integrals (ERIs), have been explored previously. \cite{orlando2012new, sun2023exact} Exact exchange computations using four-center ERIs have also been implemented on graphics processing units (GPUs) for large $\Gamma$-point calculations. \cite{wang2024fast}
Furthermore, the sparsity of the density matrix in insulating systems enables linear-scaling implementations. \cite{ochsenfeld1998linear, tymczak2005linear}
However, the asymptotic linear-scaling regime sets in only for very large systems, and low-rank approximations for the ERIs have been more widely adopted to accelerate exact-exchange computation.

Gaussian density fitting (DF), also known as resolution of the identity (RI), is the most widely used low-rank approximation for evaluating both Coulomb and exact-exchange contributions. \cite{baerends1973self,sun2017gaussian, patterson2020density,ye2021fast,dinh2026efficient,lazarski2015density}
While Gaussian DF reduces the number of elements in the integral tensors that must be computed (without sparsity considerations), its formal scaling is quartic in the number of atoms, limiting its use to medium-sized systems.
Local Gaussian density fitting, which restricts each fit to a spatially localized subset of auxiliary functions, can address this scaling limitation and has been applied to periodic~\cite{wang2020efficient,bussy2024efficient,kokott2024efficient} systems, building on ideas from molecular developments.~\cite{manzer2014efficient,sodt2008hartree} 
For periodic calculations, PWs provide an alternative to the Gaussian auxiliary functions as in the Gaussian and Plane Waves (GPW) \cite{vandevondele2005quickstep} DF approach pioneered by the CP2K developers.
However, this approach requires the use of pseudopotentials since it is prohibitively expensive to represent core orbitals using PWs. 
The Gaussian and augmented plane wave (GAPW) \cite{krack2000all, lippert1999gaussian} method was subsequently developed to enable all-electron calculations.
Complementary to the DF effort, the occupied-orbital RI-K (occ-RI-K) method \cite{manzer2014efficient} was introduced to reduce the prefactor for large-basis-set calculations.
The method has also been extended to periodic systems using GTOs within the GPW framework \cite{lee2022faster}, and a similar approach for PWs, called the Adaptively Compressed Exchange (ACE),~\cite{lin2016adaptively} algorithm was also developed.

Another approach employs the pseudospectral method \cite{friesner1985solution,friesner1987solution}, where one-electron coordinates are handled through a real-space grid.
This approach can be considered as factorizing the pair density on real-space grid points and is closely related to the chain of sphere method developed by Neese et al. \cite{neese2009efficient}
and the seminumerical exchange method. \cite{dicenso2026data, hohenstein2026compensated}
The approach has also been extended to $\Gamma$-point solid-state calculations by Sharma et al. \cite{sharma2022fast}
Further decomposition of the ERIs can be done through tensor hypercontraction (THC), \cite{smyser2024use, qin2023interpolative, yang2026ab, zhu2026interpolative, paulicks2026benchmarking} reducing the scaling of exact-exchange computation to cubic in system size without relying on any sparsity.
However, the overhead of constructing the THC decomposition can limit the efficiency of THC-based SCF calculations.~\cite{lee2020systematically} 
We note recent work that has reduced the cost of this step.
\cite{hillers2025lowering}
For periodic hybrid DFT calculations, the interpolative separable density fitting (ISDF) approach~\cite{lu2015compression} has been applied to periodic systems within both the GTO-based GPW framework \cite{rettig2023even} and within the PW framework. \cite{hu2017interpolative, dong2018interpolative}
For calculations with $\mathbf k$-point sampling, THC algorithms reduce the scaling of exact exchange computation to $\mathcal{O}(N_k)$.\cite{rettig2023even, wu2022low}

In this work, we combine THC with a numerical evaluation of three-center DF integrals to accelerate periodic exact exchange in an all-electron GTO basis. 
{This strategy is a periodic version of the dual-grid THC approach developed by Song and Martínez for molecular MP2 calculations.\cite{song2017analytical}}
The resulting algorithm scales as $\mathcal{O}(N^3   N_k)$, compared with $\mathcal{O}(N^4   N_k^2)$ from the traditional periodic \textit{global} Gaussian DF approach.
We also construct an occupied-space variant by extending our previous THC-oo-K algorithm for the GPW framework~\cite{rettig2023even}  to the all-electron formulation.
The new THC-DF-oo-K algorithm has similar $\mathcal{O}(N_k)$ scaling and, by fitting only occupied orbital products, has no explicit dependence on basis set size in the number of interpolation points.
To the best of our knowledge, these are the first THC algorithms for periodic exact exchange in an all-electron GTOs framework.
Combined with the recently developed periodic Fourier-Transformed Coulomb method, \cite{dinh2026efficient, dinh2025distance} our hybrid DFT achieves an overall $\mathcal{O}(N_k)$ scaling and supports traditional molecular Gaussian basis sets, including tightly localized core functions.

This paper is organized as follows: 
(1) we review the theory of THC based on least-squares interpolative density fitting for all-electron calculations, 
(2) we describe the THC-DF-AO-K and THC-DF-oo-K algorithms with the dual-grid formulation,
(3) we evaluate their numerical accuracy and computational scaling,
(4) we benchmark their computational performance against other exact exchange algorithms,
(5) we assess the predictive accuracy of modern hybrid functionals for bulk band gaps and interlayer binding energies of bilayer transition metal dichalcogenides,
and (6) we perform an illustrative calculation on a layered perovskite heterostructure.

\section{Theory and implementation} \label{sec: theory}

In this work, we use $\mu, \nu, \lambda, \sigma$ to denote atomic orbitals (AOs), $i,j$ to denote molecular orbitals (MOs), $Z,Y$ to denote auxiliary basis functions, and $P,Q,g$ to denote real-space grid points.
Throughout, $N$ is the number of primary basis functions, $N_{\text{occ}}$ is the number of occupied orbitals, $N_{\text{aux}}$ is the number of auxiliary basis functions, $N_{g}$ is the number of real-space grid points in the parent grid, $N_{\text{ISDF}}$ is the number of interpolation grid points, and $N_k$ is the number of $\mathbf k$-points.
We denote the volume of the computational unit cell by $\Omega$.

\subsection{Review of $\mathbf k$-point tensor hypercontraction}

In periodic quantum chemistry calculations with GTOs, a common choice for the one-particle basis is Bloch orbitals,
\begin{equation} \label{eq: CGTOs on grid}
    \phi_{\mu}^{\mathbf{k}}(\mathbf{r}) = \frac{1}{\sqrt{N_k}} \sum_{\mathbf{n}} e^{i \mathbf{k} \mathbf{R}_{\mathbf{n}}}   \phi_{\mu}^{\mathbf{n}}(\mathbf{r}),
\end{equation}
where $\phi_{\mu}^{\mathbf{n}}(\mathbf{r}) = \phi_{\mu}(\mathbf{r} - \mathbf{R}_{\mathbf{n}})$, and $\mathbf{R}_{\mathbf{n}}$ is the direct translation vector corresponding to unit cell $\mathbf{n}$.
In this work, we employ the Monkhorst--Pack scheme to generate a uniform grid of $\mathbf k$-points in the first Brillouin zone. \cite{monkhorst1976special}
We note that the use of uniform $\mathbf k$-point sampling is essential in achieving $\mathcal{O}(N_k)$ scaling algorithm, as discussed in detail later.
In the Bloch orbital basis, the Fock matrix is block diagonal across different $\mathbf k$-points, enabling efficient diagonalization and storage.
However, one needs to perform a lattice sum, as presented in \cref{eq: CGTOs on grid}, to transform real-space quantities to the $\mathbf k$-point representation. 

In the periodic DF approximation, the AO pair density, $\rho_{\mu\nu}^{\mathbf{k}, \mathbf{q}}(\mathbf{r}) = \phi_{\mu}^{\mathbf{k}*}(\mathbf{r})   \phi_{\nu}^{\mathbf{k +q}}(\mathbf{r})$,  is expanded in a set of auxiliary functions
\begin{equation} \label{eq: DF approximation}
    \rho_{\mu\nu}^{\mathbf{k}, \mathbf{q}}(\mathbf{r}) \approx 
    \sum_Z C_{\mu^{-\mathbf{k}} \nu^{\mathbf{k} + \mathbf{q}} }^{Z^{-\mathbf{q}} }   \phi_{Z}^{-\mathbf{q}}(\mathbf{r}),
\end{equation}
where $C_{\mu^{-\mathbf{k}} \nu^{\mathbf{k} + \mathbf{q}} }^{Z^{-\mathbf{q}} }$ are density fitting coefficients. Given the expression above, the DF approximation to the periodic four-center ERI integral is given by
\begin{equation} \label{eq: DR ERI}
\begin{aligned}
    (\mu^{-\mathbf{k}}\nu^{\mathbf{k}+\mathbf{q}}
    | \lambda^{-(\mathbf{k}'+\mathbf{q})} \sigma^{\mathbf{k}'}) \approx \sum_{YZ} & (\mu^{-\mathbf{k}}\nu^{\mathbf{k}+\mathbf{q}} | Z^{-\mathbf{q}} )    (Z^{\mathbf{q}} | Y^{-\mathbf{q}})^{-1}    \\
    &(Y^{\mathbf{q}} | \lambda^{-(\mathbf{k}'+\mathbf{q})} \sigma^{\mathbf{k}'}),    
\end{aligned}
\end{equation}
where the two-electron three-center (2e3c) DF integral can be computed through the range-separation technique as follows,
\begin{equation} \label{eq: 2e3c DF integral}
\begin{aligned}
    (Z^{-\mathbf q} |
        \mu^{-\mathbf k}\nu^{\mathbf k+\mathbf q} &)
    = \sum_{\mathbf m,\mathbf n}
       e^{-i\mathbf{q} \mathbf R_{\mathbf m}}
       e^{i(\mathbf{k} + \mathbf{q}) \mathbf R_{\mathbf n}}  
       ( Z^{\mathbf m} \mid \mu^{\mathbf 0}\nu^{\mathbf n} )_{\omega} \\
    &+ \frac{4\pi}{\Omega}
       \sum_{\mathbf{G} + \mathbf{q} \neq \mathbf{0} }
       \frac{e^{-|\mathbf G+\mathbf q|^2/(4\omega^2)}}
            {|\mathbf G+\mathbf q|^2}
       (Z|\mathbf{G} + \mathbf{q})^{*} 
       \rho_{\mu\nu}^{\mathbf k,\mathbf q}(\mathbf G) \\
    &- \delta_{\mathbf q,\mathbf 0}
       \frac{\pi}{\Omega\omega^2}   Q_Z   O_{\mu\nu}^{\mathbf k}.
\end{aligned}
\end{equation}
Here, $(Z| \mathbf{G} + \mathbf{q})$ is the Fourier transform of the auxiliary basis function,
\begin{equation} \label{eq: FT of aux function}
    (Z|\mathbf{G} + \mathbf{q}) = \int d\mathbf{r} \phi_{Z}^{\mathbf{0}}(\mathbf{r})   e^{-i (\mathbf{G} + \mathbf{q}) \mathbf{r}},
\end{equation}
$( Z^{\mathbf m} \mid \mu^{\mathbf 0}\nu^{\mathbf n} )_{\omega}$ is the short-range three-center integral, $Q_Z$ is the charge of the auxiliary function, and $O_{\mu\nu}^{\mathbf{k}}$ is the overlap matrix or the charge of the pair density.
Without any sparsity consideration, the cost of forming $(Z^{-\mathbf q} | \mu^{-\mathbf k}\nu^{\mathbf k+\mathbf q} )$ is at least $\mathcal{O}(N_\text{aux}   N^2   N_k^2)$.
Similarly, the storage requirement also scales as $\mathcal{O}(N_\text{aux}   N^2   N_k^2)$.

In periodic THC, the AOs pair density, $\rho_{\mu\nu}^{\mathbf{k}, \mathbf{q}}(\mathbf{r}) = \phi_{\mu}^{\mathbf{k}*}(\mathbf{r})   \phi_{\nu}^{\mathbf{k +q}}(\mathbf{r})$, is approximated by a set of interpolation vectors $\{ \xi_P^{\mathbf{q}}(\mathbf{r}) \}$,
\begin{equation} \label{eq: ao product approximation}
    \rho_{\mu\nu}^{\mathbf{k}, \mathbf{q}}(\mathbf{r})   \sqrt{w(\mathbf{r})} \approx \sum_{P} \rho_{\mu\nu}^{\mathbf{k}, \mathbf{q}}(\mathbf{r}_P)   \sqrt{w(\mathbf{r}_P)}   \xi_P^{\mathbf{q}}(\mathbf{r}),
\end{equation}
where $\{ \mathbf{r} \}$ is real-space grid points, $\{ \mathbf{r}_P \}$ is interpolation points, and $w(\mathbf{r})$ is grid weights. 
The set of interpolation points $\{ \mathbf{r}_P \}$ can be selected in various ways, such as QR decomposition, \cite{lu2015compression} Voronoi tessellation (CVT) through K-Means Clustering, \cite{dong2018interpolative} and pivoted Cholesky decomposition.\cite{matthews2020improved}
Quadrature weights capture the geometric information of the real-space grid points and are crucial for interpolation point selection and the accuracy of integrals reconstructed from the THC intermediates.
In practice, we can use different powers of $w(\mathbf{r})$ in \cref{eq: ao product approximation}. 
For example, an alternative choice in the past has been the use of $w(\mathbf{r})$ \cite{lee2020systematically}, where the weighted pair density can be integrated numerically to the AO overlap matrix.
Here, we use the square-root weighting in \cref{eq: ao product approximation}, which yields accurate and stable SCF energies in our calculations.
Compared to periodic DF, THC fully separates the orbital pair indices, enabling lower scaling for subsequent tensor contractions and reducing storage requirements.

The THC factorization of periodic four-center ERI with $\mathbf k$-point sampling follows, \cite{hillers2025accelerating, hillers2025lowering}
\begin{equation} \label{eq: periodic thc eri}
    (\mu^{-\mathbf{k}}\nu^{\mathbf{k}+\mathbf{q}}
    | \lambda^{-(\mathbf{k}'+\mathbf{q})} \sigma^{\mathbf{k}'})
    \simeq 
    \sum_{PQ} (X_{\mu P}^{\mathbf{k}}  )^*
    X_{\nu P}^{\mathbf{k}+\mathbf{q}}  
    M_{PQ}^{\mathbf{q}}  
    (X_{\lambda Q}^{\mathbf{k}'+\mathbf{q}}  )^*
    X_{\sigma Q}^{\mathbf{k}'},
\end{equation}
where the THC core tensor is
\begin{equation} \label{eq: periodic M def}
    M_{PQ}^{\mathbf{q}} = \iint \textrm{d}\mathbf{r}_1 \textrm{d}\mathbf{r}_2 \frac{ (\xi_P^{\mathbf{q}}(\mathbf{r}_1))^{*}   \xi_Q^{\mathbf{q}}(\mathbf{r}_2) }{|\mathbf{r}_{1}-\mathbf r_2|},
\end{equation}
and the weighted collocation matrix $X_{\mu P}^{\mathbf{k}}$ is
\begin{equation} \label{eq: collocation matrix def}
    X^{\mathbf{k}}_{\mu P} = \sqrt[4]{w(\mathbf{r}_P)}   \phi^{\mathbf{k}}_{\mu}(\mathbf{r}_P).  
\end{equation}
This representation reduces the static storage requirement for the ERI \cite{lu2015compression} to quadratic scaling, compared to the traditional cubic scaling of Gaussian-based DF, with respect to the number of basis functions.
Furthermore, the storage with respect to the number of $\mathbf k$-points is reduced to linear scaling compared to the quadratic scaling in DF approximation (\cref{eq: 2e3c DF integral}).
Overall, two key components in THC factorization are (1) selecting interpolation points $\{ \mathbf{r}_P \}$ and (2) computing the THC core tensor $\mathbf{M}^{\mathbf{q}}$ or interpolation vectors $\xi_P^{\mathbf{q}}(\mathbf{r})$.
We discuss these steps in subsequent sections.

\subsection{Interpolation points selection} \label{sec: point selection}

In our work, the point selection is done through pivoted Cholesky~\cite{matthews2020improved} on the following metric matrix,
\begin{equation} \label{eq: gram metric for cholesky}
    S^{\mathbf{q}}(\mathbf{r}, \mathbf{r}') = \sum_{\mu\nu} \sum_{\mathbf{k}} \sqrt{w(\mathbf{r})   w(\mathbf{r}')}  (\rho_{\mu\nu}^{\mathbf{k}, \mathbf{q}}(\mathbf{r}))^*   \rho_{\mu\nu}^{\mathbf{k}, \mathbf{q}}(\mathbf{r}').
\end{equation}
Instead of selecting points at every $\mathbf{q}$, we select the set of points at $\mathbf{q} = \mathbf{0}$ and reuse them to fit all AO pair densities. \cite{yeh2023low}
Therefore, the cost of constructing the metric matrix for point selection scales as $\mathcal{O}(N_k)$.
The stopping criterion for the pivoted Cholesky decomposition is determined by the user-specified parameter $c_{\text{ISDF}}$, which is the ratio of the number of interpolation points to the number of AOs in AO-based THC or to the number of occupied orbitals in THC-DF-oo-K.

We note that evaluating the rows of the metric matrix $S^{\mathbf q}(\mathbf{r}, \mathbf{r}')$ can be computationally expensive when performing supercell calculations.
We offer an alternative approach, which we term \textit{batched} pivoted Cholesky, to accelerate interpolation-point selection.
In our implementation, we group the atom-centered grid points by their parent atom and perform a separate pivoted Cholesky decomposition for each batch.
For atom $A$, we select points using the $\mathbf{q}=\mathbf{0}$ block of the metric
\begin{equation} \label{eq: atomic gram metric for cholesky}
    S^{\mathbf{q}}(\mathbf{r}_A, \mathbf{r}'_A) = \sum_{\mu\nu} \sum_{\mathbf{k}} \sqrt{ w(\mathbf{r}_A)   w(\mathbf{r}'_A)}  (\rho_{\mu\nu}^{\mathbf{k}, \mathbf{q}}(\mathbf{r}_A)   )^*\rho_{\mu\nu}^{\mathbf{k}, \mathbf{q}}(\mathbf{r}'_A),
\end{equation}
where $\mathbf{r}_A$ and $\mathbf{r}'_A$ are grid points assigned to atom $A$.
After the initial \textit{batched} pivoted Cholesky step, we collect the grid points selected from all batches and perform a final pivoted Cholesky decomposition on the metric restricted to those points.
We note that the \textit{batched} pivoted Cholesky scheme is only applicable to the THC formulation in the AO basis.
For MO-based THC, including THC-DF-oo-K, we only use the \textit{global} pivoted Cholesky for interpolation point selection.

\subsection{$\mathbf k$-point THC-DF} \label{sec: kpt THC-DF}

Once the interpolation points $\{\mathbf{r}_P\}$ have been selected, the interpolation vectors, $\xi_K^{\mathbf{q}}(\mathbf{r})$, can be obtained from a least-squares fit,
\begin{equation} \label{eq: interpolation vector least square fit}
    \xi_K^{\mathbf{q}}(\mathbf{r})
    = \sum_{\mathbf{k}} \sum_{\mu\nu} \sum_L
    \sqrt{w(\mathbf{r})}   \rho_{\mu \nu}^{\mathbf{k}, \mathbf{q}}(\mathbf{r})   X_{\mu L}^{\mathbf{k}}
      (X_{\nu L}^{\mathbf{k}+\mathbf{q}})^*
      [(\mathbf{S}^{\mathbf{q}})^{-1}]_{KL}.
\end{equation}
where the periodic THC metric matrix is defined as
\begin{equation} \label{eq: AO-ISDF metric}
    S_{KL}^{\mathbf{q}} = \sum_{\mathbf{k}} \Biggl( \sum_{\mu} X_{\mu K}^{\mathbf{k}}   (X_{\mu L}^{\mathbf{k}})^*  \Biggl) 
    \Biggl( \sum_{\nu} 
    (X_{\nu K}^{\mathbf{k} + \mathbf{q}})^*
    X_{\nu L}^{\mathbf{k} + \mathbf{q}} \Biggl).
\end{equation}
Due to the separable structure of THC factorization, the cost of constructing the metric matrix above scales cubically with the number of basis functions in the unit cell and linearly with the number of $\mathbf k$-points.
Here, the contraction of the form $\sum_{\mathbf{k}} \tilde{X}_{KL}^{\mathbf{k}}   \tilde{X}_{KL}^{\mathbf{k} + \mathbf{q}}$ can be done in $\tilde{\mathcal{O}}(N_k   N_{\text{ISDF}}^2)$ using the convolution via fast Fourier transform (FFT).
We note that inverting the metric matrix $\mathbf{S}$, a cubic-scaling step, can also take significant time due to a large prefactor and can be reduced through a \textit{local} THC approach. \cite{song2017atomic} 

Several strategies can be used to evaluate the THC core matrix.
For a uniform grid, one can form the interpolation vector $\xi^{\mathbf{q}}_K(\mathbf{r})$ explicitly and use FFT to construct $\mathbf{M}$ in PWs representation. \cite{rettig2023even}
However, for all-electron calculations, this is no longer an option due to the core electrons.
In this case, one may evaluate \cref{eq: periodic M def} directly using numerical integration.
However, the number of grid points required to handle the Coulomb singularity would be too large to be practically useful.~\cite{parrish2012tensor,lee2020systematically} 
Hence, the most cost-effective approach is to project the interpolation vectors $\xi_{P}^{\mathbf{q}}(\mathbf{r})$ onto an auxiliary basis set and use the right-hand side of \cref{eq: interpolation vector least square fit} to evaluate the THC core tensor.~\cite{parrish2012tensor, hohenstein2012tensor, lee2020systematically}
In this scheme, the interpolation vectors $\xi_{P}^{\mathbf{q}}(\mathbf{r})$ are not formed explicitly, and the matrix $\mathbf{M}$ can be evaluated via analytic Coulomb integrals.
This use of THC factorization with DF approximations to the ERI is known as THC-DF.
One of the key intermediates in the formation of $\mathbf{M}$ is the Coulomb half-kernel,
\begin{equation} \label{eq: D naive DF}
\begin{aligned}
    D_{PZ}^{\mathbf{q}}
    = \sum_{\mathbf{k}} \sum_{\mu\nu Q} \sum_{Y}
    (Z^{-\mathbf{q}} | Y^{\mathbf{q}})^{-1/2}   (Y^{-\mathbf{q}}|\mu^{-\mathbf{k}}\nu^{\mathbf{k}+\mathbf{q}})   \\
    X_{\mu Q}^{\mathbf{k}}
    (X_{\nu Q}^{\mathbf{k}+\mathbf{q}})^*   
    \left[(\mathbf{S}^{\mathbf{q}})^{-1}\right]_{PQ}.
\end{aligned}
\end{equation}
The THC core tensor $\mathbf{M}$ then follows,
\begin{equation} \label{eq: M from D}
    M_{PQ}^{\mathbf{q}} = \sum_{Z} (D_{PZ}^{\mathbf{q}})^{*}   D_{QZ}^{\mathbf{q}}.
\end{equation}
To form the $\mathbf{D}$ matrix above, we have to evaluate the 2e3c DF integral $(Z^{-\mathbf{q}} | \mu^{-\mathbf{k}} \nu^{\mathbf{k} + \mathbf{q}})$ as in \cref{eq: 2e3c DF integral}, which scales as $\mathcal{O}(N_k^2)$.
Furthermore, using three-center integrals couples the basis function indices.
Therefore, computing \textbf{D} matrix scales quartically with respect to the system size unless shellpair sparsity is accounted for. \cite{lee2020systematically}
Overall, the THC-DF approach with analytical evaluation of the three-center DF integrals retains the quadratic $\mathbf k$-point scaling of the conventional DF approach. \cite{patterson2020density}
Combined with the additional contractions needed to form the THC intermediates, this can make THC-DF more expensive than the conventional DF algorithm.

\subsection{Dual-grid $\mathbf k$-point THC-DF} \label{sec: dual-grid kpt THC-DF}

Inspired by the semi-numerical approach \cite{neese2009efficient, laqua2020highly} and the pseudospectral method, \cite{friesner1985solution, friesner1987solution} we further factorize the three-center integral with an atom-centered grid, enabling $\mathbf{M}$ build that scales as $\mathcal{O}(N_k)$.
A related idea appears in recent work on an $\mathcal{O}(N^3)$ method for many-body calculations in molecular systems. \cite{zhang2026formal, zhang2026formal_2, zhang2025block}
Specifically, given a set of dense atom-centered grid points $\{ \mathbf{r}_g \}$, we have,
\begin{equation} \label{eq: 2e3c factorization}
    (Z^{-\mathbf{q}} | \mu^{-\mathbf{k}} \nu^{\mathbf{k} + \mathbf{q}}) \approx \sum_{g} (Z^{-\mathbf{q}} | \mathbf{r}_g)   (X_{\mu g}^{\mathbf{k}})^*   X_{\nu g}^{\mathbf{k} + \mathbf{q}},
\end{equation}
where $(Z^{-\mathbf{q}} | \mathbf{r}_g)$ is the potential of the Bloch auxiliary function at the grid point $\mathbf{r}_g$ and is defined as,
\begin{equation} \label{eq: aux pot on grid}
\begin{split}
    (Z^{-\mathbf{q}} | \mathbf{r}_g) = & w_g^{1/2}   \left[ \sum_{\mathbf{n}} e^{-i\mathbf{q} \mathbf{R}_\mathbf{n}} \int d \mathbf{r}   \phi_Z^{\mathbf{n}}(\mathbf{r})   \frac{\text{erfc}(\omega |\mathbf{r} - \mathbf{r}_g|) }{|\mathbf{r} - \mathbf{r}_g|} \right. 
    \\ &+ \frac{1}{\Omega} \sum_{\mathbf{G} + \mathbf{q} \neq \mathbf{0}} (Z|\mathbf{G} +\mathbf{q})^{*}   \frac{4\pi e^{-|\mathbf{G} + \mathbf{q}|^2/(4 \omega^2)}}{ |\mathbf{G} + \mathbf{q}|^2}   e^{-i (\mathbf{G} + \mathbf{q})   \mathbf{r}_g } 
    \\ &- \left. \delta_{\mathbf{q}, \mathbf{0}}   \frac{\pi}{\Omega \omega^2}   (Z | \mathbf{0}) \right].
\end{split}
\end{equation}
In \cref{eq: aux pot on grid}, the divergence of the Coulomb interaction is handled through the Ewald summation. \cite{sun2023exact, ye2021fast, saunders1992electrostatic}
We discuss integral screening for both short- and long-range interactions in \cref{sec: integral screening}.
In our calculations, we use atom-centered grids with a modified partition function that scales linearly with the number of atoms.~\cite{franchini2013becke}
The two-electron two-center (2e2c) integral $(Z^{-\mathbf{q}} | Y^{\mathbf{q}})$ is also computed using the range-separation technique.
We then transform the auxiliary Coulomb potentials on real-space grid points using the inverse square root of the 2e2c integral to obtain
\begin{equation} \label{eq: normalized aux pot on grid}
    B_{Zg}^{\mathbf{q}} = \sum_{Y} (Z^{-\mathbf{q}} | Y^{\mathbf{q}})^{-1/2}   (Y^{-\mathbf{q}} | \mathbf{r}_g).
\end{equation}

Both the evaluation of the weighted collocation matrix, $X_{\mu g}^{\mathbf{k}}$, and the auxiliary-potential matrix, $B_{Z g}^{\mathbf{q}}$, scales linearly in $N_k$. 
Furthermore, the use of dual-grid factorization avoids the explicit formation of the 2e3c DF integral, eliminating all $\mathcal{O}(N_k^2)$ steps.
This factorization also fully separates the basis-function indices, as in the GPW approach \cite{rettig2023even}, enabling $\mathcal{O}(N_k)$ cost for subsequent tensor contractions for the \textbf{M} build.
The Coulomb half-kernel with the factorized 2e3c DF integral is given by
\begin{equation} \label{eq: periodic D matrix}
\begin{aligned}
    D_{PZ}^{[nn],\mathbf{q}} = \sum_{Q g} \sum_{\mu \nu} \sum_{\mathbf{k}} B_{Zg}^{\mathbf{q}}   (X_{\mu g}^{\mathbf{k} })^{*}   X_{\nu g}^{\mathbf{k} + \mathbf{q}}   X_{\mu Q}^{\mathbf{k}}
      (X_{\nu Q}^{\mathbf{k} + \mathbf{q} })^{*}   [(\mathbf{S}^{[nn],\mathbf{q}})^{-1}]_{PQ}, 
\end{aligned}
\end{equation}
where [nn] indicates the fitting to the AO pair density. We present our implementation for evaluating the Coulomb half-kernel and the THC core matrix in \cref{alg:M build THC-DF-AO-K}.

\begin{algorithm}[H]
\caption{\textbf{M}-build for AO-based THC-DF}
\label{alg:M build THC-DF-AO-K}
\begin{algorithmic}
    \Require $X_{\mu g}^{\mathbf{k}}$, $X_{\mu P}^{\mathbf{k}}$, $B_{Zg}^{\mathbf{q}}$,
         and $(\mathbf{S}^{[nn], \mathbf q})^{-1}$
    \State $A_{gQ}^{\mathbf k} \leftarrow
        \sum_{\mu} (X_{\mu g}^{\mathbf{k}})^{*}   X_{\mu Q}^{\mathbf k}$ \hfill $\mathcal{O}(N_k N N_g N_{\mathrm{ISDF}})$
    \State $C_{gQ}^{\mathbf q} \leftarrow
        \sum_{\mathbf{k}} A_{gQ}^{\mathbf{k}}  
        (A_{gQ}^{\mathbf k + \mathbf q})^{*} $ \hfill $\tilde{\mathcal{O}}(N_k N_g N_{\mathrm{ISDF}})$
    \State $T_{QZ}^{\mathbf q} \leftarrow
        \sum_g C_{gQ}^{\mathbf q}   B_{Zg}^{\mathbf q} $
        \hfill $\mathcal{O}(N_k N_g N_{\mathrm{ISDF}} N_{\mathrm{aux}})$
    \State $D_{PZ}^{[nn], \mathbf q} \leftarrow
        \sum_Q [(S^{[nn], \mathbf q})^{-1}]_{PQ}   T_{QZ}^{\mathbf q}$ \hfill $\mathcal{O}(N_k N_{\mathrm{ISDF}}^2 N_{\mathrm{aux}})$
    \State $M_{PQ}^{[nn], \mathbf{q}} \leftarrow \sum\limits_{Z} (D_{PZ}^{[nn], \mathbf{q}})^{*}   D_{QZ}^{[nn], \mathbf{q} } \hfill \mathcal{O}(N_k N_{\text{aux}} N_{\text{ISDF}}^2 ) $
\end{algorithmic}
\end{algorithm}

\subsection{Dual-grid THC-DF-AO-K} \label{sec: THC-DF-AO-K}

\noindent
Given the AO-based THC intermediates, we can then compute the periodic exact exchange matrix as follows,
\begin{equation} \label{eq: ao-thc-df-k}
    K_{\mu\nu}^{\mathbf{k}} = \sum_{\lambda \sigma} \sum_{PQ} \sum_{\mathbf{q}} 
    (X_{\mu P}^{\mathbf{k}})^*   X_{\lambda P}^{\mathbf{k} + \mathbf{q}}   M_{PQ}^{[nn], \mathbf{q}}   
    (X_{\sigma Q}^{\mathbf{k} + \mathbf{q}})^*   X_{\nu Q}^{\mathbf{k}}   P_{\lambda \sigma}^{\mathbf{k} + \mathbf{q}},
\end{equation}
where $P_{\lambda \sigma}^{\mathbf{k} + \mathbf{q}} = \sum_{i} C_{i \lambda}^{\mathbf{k} + \mathbf{q}}   (C_{i \sigma}^{\mathbf{k} + \mathbf{q}})^*$ and $C_{\mu i}^{\mathbf{k}}$ is the MOs coefficient matrix.
The THC kernel $\mathbf{M}^{[nn], \mathbf{q}}$ and the collocation matrix are computed once at the beginning of SCF iterations and saved in memory. 
Both initialization and per-iteration steps scale as $\tilde{\mathcal{O}}(N_k)$ through extensive use of convolutions.
The number of interpolation points will be proportional to the number of basis functions, $N_{\text{ISDF}}^{[nn]} = c_{\text{ISDF}}^{[nn]}   N$.
Details of the implementation are given in \cref{alg:thc-df-ao-k}.
We present the computational scaling analysis in \cref{sec: THC-DF scaling}.

\begin{algorithm}[H]
\caption{THC-DF-AO-K algorithm}
\label{alg:thc-df-ao-k}
\begin{algorithmic}
      \State Form $X_{\mu g}^{\mathbf{k}}$ (\cref{eq: collocation matrix def} and \cref{eq: CGTOs on grid}) $ \hfill \mathcal{O}(N_k N N_g)$
      \State $\text{Select } \{ \mathbf{r}_P \} \text{ through pivoted Cholesky}$ 
      \State Form $X_{\mu P}^{\mathbf{k}}$ (\cref{eq: collocation matrix def} and \cref{eq: CGTOs on grid})  $ \hfill \mathcal{O}(N_k N N_{\text{ISDF}})$
      \State Evaluate $(Z^{\mathbf{q}} | Y^{-\mathbf{q}})^{-1/2}$ and $(Z^{\mathbf{q}}|\mathbf{r}_g)$
      \State Form $B_{Z g}^{\mathbf{q}}$  (\cref{eq: normalized aux pot on grid}) \hfill  $\mathcal{O}( N_k N_{\text{aux}}^2 N_g )$
      \State Form $S_{KL}^{[nn], \mathbf{q}}$ (\cref{eq: AO-ISDF metric}) \hfill $\mathcal{O}(N_k N N_{\text{ISDF}}^2)$
      \State Pseudoinverse of $S_{KL}^{[nn], \mathbf{q}}$ \hfill $\mathcal{O}(N_k N_{\text{ISDF}}^3)$
      \State Form $M_{PQ}^{[nn], \mathbf{q}}$ (\cref{alg:M build THC-DF-AO-K})
      \While{SCF}
        \State $X_{i P}^{\mathbf{k}} \leftarrow \sum\limits_{\mu} C_{\mu i}^{\mathbf{k}}   X_{\mu P}^{\mathbf{k}} \hfill \mathcal{O}(N_k N_{\text{occ}} N N_{\text{ISDF}}) $ 
        \State $N_{PQ}^{[nn], \mathbf{k}} \leftarrow \sum\limits_{\mathbf{q}} M_{PQ}^{[nn], \mathbf{q}}   \left[ \sum\limits_{i} X_{i P}^{\mathbf{k}+\mathbf{q}}   (X_{iQ}^{\mathbf{k}+\mathbf{q}})^{*} \right]$ \hfill $\tilde{\mathcal{O}}(N_k  N_{\text{occ}} N_{\text{ISDF}}^2)$
        \State $K_{\mu\nu}^{\mathbf{k}} \leftarrow \sum\limits_{PQ} (X_{\mu P}^{\mathbf{k}})^{*}    N_{PQ}^{[nn], \mathbf{k}}   X_{\nu Q}^{\mathbf{k}}$ \hfill $\mathcal{O}(N_k N N_{\text{ISDF}}^2)$
      \EndWhile
\end{algorithmic}
\end{algorithm}

\subsection{Dual-grid THC-DF-oo-K} \label{sec: THC-DF-oo-K}

In practice, THC-DF-AO-K can require a large number of interpolation points, $N_{\text{ISDF}}$, when using high-quality basis sets such as TZ or QZ. 
This significantly increases the overhead of constructing the $\mathbf{M}$ matrix during initialization.
Furthermore, storing $M_{PQ}^{[nn], \mathbf{q}}$ requires $\mathcal{O}(N_{\text{ISDF}}^2   N_k)$ memory, which presents a major memory bottleneck.
To reduce the number of ISDF points, we can perform the fit for only the occupied--occupied (\textit{oo}) block of the pair density. 
This is motivated by the fact that one only needs the $\textit{oo}$-block to evaluate the exact exchange energy.
Since the rank of the occupied orbital space is much smaller than the initial atomic orbital space, we expect to have significantly fewer interpolation points while maintaining accurate SCF energies. \cite{rettig2023even}
Therefore, we choose the number of interpolation points to be proportional to $N_{\text{occ}}$: $N_{\text{ISDF}}^{[oo]} = c_{\text{ISDF}}^{[oo]} N_{\text{occ}}$.
Here, [oo] indicates the fit to the MOs pair density.

In THC-DF-oo-K, we expand the occupied orbital products, $\rho_{ij}^{\mathbf{k}, \mathbf{q}}(\mathbf{r}) = 
(\phi_{i}^{\mathbf{k}}(\mathbf{r})   )^*
\phi_{j}^{\mathbf{k} + \mathbf{q}}(\mathbf{r})$, as follows,
\begin{equation} \label{eq: oo fit}
    \rho_{ij}^{\mathbf{k}, \mathbf{q}}(\mathbf{r})   \sqrt{w(\mathbf{r})} \approx \sum_{P} \rho_{ij}^{\mathbf{k}, \mathbf{q}}(\mathbf{r}_P)   \sqrt{w(\mathbf{r}_P)}   \xi_P^{[oo], \mathbf{q}}(\mathbf{r}),
\end{equation}
and the Gram metric matrix is given by the inner product between pair densities in the occupied-orbital space as
\begin{equation} \label{eq: oo-ISDF metric}
    S_{KL}^{[oo], \mathbf{q}} = \sum_{\mathbf{k}} \left( \sum_{i} X_{iK}^{\mathbf{k}}   (X_{iL}^{\mathbf{k}})^*  \right) \left( \sum_{j} 
    (X_{jK}^{\mathbf{k} + \mathbf{q}})^*   X_{jL}^{\mathbf{k} + \mathbf{q}} \right).
\end{equation}
The cost of evaluating this metric matrix also scales linearly with the number of $\mathbf k$-points, similar to the AO-based THC approach. The Coulomb half-kernel is then given by
\begin{equation} \label{eq: half-formed M in ooK}
\begin{aligned}
    D_{PZ}^{[oo],\mathbf{q}} = \sum_{Q g} \sum_{ij} \sum_{\mathbf{k}} B_{Zg}^{\mathbf{q}}    (X_{ig}^{\mathbf{k}}   )^*X_{jg}^{\mathbf{k} + \mathbf{q}}   X_{i Q}^{\mathbf{k}}
      (X_{j Q}^{\mathbf{k} + \mathbf{q}} )^*  [(\mathbf{S}^{[oo],\mathbf{q}})^{-1}]_{PQ},
\end{aligned}
\end{equation}
which can then be constructed in $\mathcal{O}(N_k)$, similar to \cref{alg:M build THC-DF-AO-K}. The matrix $\mathbf{M}^{[oo], \mathbf{q}}$ is given by

\begin{equation}
    M_{PQ}^{[oo],\mathbf{q}} = \sum_{Z} (D_{PZ}^{[oo], \mathbf{q}})^{*}  D_{QZ}^{[oo], \mathbf{q}}.
\end{equation}
The exact exchange energy contribution is
\begin{equation} \label{eq: oo energy}
    E_X = - \frac{1}{2} \sum_{P,Q} \sum_{i,j} \sum_{\mathbf{k}, \mathbf{q}} (X_{iP}^{\mathbf{k}}   )^*X_{jP}^{\mathbf{k} + \mathbf{q}}   M_{PQ}^{[oo],\mathbf{q}}   (X_{jQ}^{\mathbf{k} + \mathbf{q}})^*   X_{iQ}^{\mathbf{k}}.
\end{equation}

\noindent
Since the occupied orbitals, $\phi_{i}^{\mathbf{k}}(\mathbf{r})$, change during SCF iterations, the least-squares fit of the \textit{oo} block of the pair density must be repeated at each iteration.
Therefore, both the collocation matrix $X_{iP}^{\mathbf{k}}$ and the matrix $\mathbf{M}^{[oo], \mathbf{q}}$ need to be recomputed self-consistently.

In addition, we need to compute the occupied--virtual (\textit{ov}) block of the exact exchange matrix for SCF optimization.
This can be obtained by taking the derivative of the exact exchange energy with respect to the orbital rotation parameters, $\theta_{ia}^{\mathbf{k}}$. The derivative must also include the response of $\mathbf{M}^{[oo], \mathbf{q}}$ to orbital rotations because $\mathbf{M}^{[oo], \mathbf{q}}$ depends on the occupied orbitals:~\cite{rettig2023even}
\begin{equation} \label{eq: ov block}
    K_{ai}^{\mathbf{k}} = -\left. \frac{\partial E_X}{ \partial \theta_{ai}^{ \mathbf{k} *}} \right|_{\text{$M^{[oo]}$ fixed}} - \sum_{PQ} \sum_{\mathbf{q}} \frac{\partial E_X}{ \partial M_{PQ}^{[oo], \mathbf{q}}}   \frac{\partial M_{PQ}^{[oo], \mathbf{q}}}{ \partial \theta_{ai}^{ \mathbf{k} *} }.
\end{equation}

\noindent
Given the exact exchange energy in \cref{eq: oo energy}, we obtain the expression for the \textit{vo} block of the exact exchange matrix,
\begin{equation} \label{eq: gradient of ooK}
\begin{split}
    K_{ai}^{\mathbf{k}} = &-\sum_{j, \mathbf{q}} \sum_{P,Q} (X_{aP}^{\mathbf{k}})^*   X_{jP}^{\mathbf{k+q}}   
    M^{[oo], \mathbf{q}}_{PQ}   (X_{jQ}^{\mathbf{k+q}})^*   X_{iQ}^{\mathbf{k}} \\
    &+ \sum_{j, \mathbf{q}} \sum_{P,Z, g} D_{P Z}^{[oo], \mathbf{q}}   (B_{Zg}^{\mathbf{q}}   )^*
    (X_{aP}^{\mathbf{k}})^*   X_{jP}^{\mathbf{k}+\mathbf{q}}   (X_{j g}^{\mathbf{k}+\mathbf{q}})^*
    X_{i g}^{\mathbf{k}} \\
    &+ \sum_{j, \mathbf{q}} \sum_{P, Z, g} (D_{P Z}^{[oo], \mathbf{q}})^*   B_{Zg}^{\mathbf{q}}   X_{iP}^{\mathbf{k}}   (X_{jP}^{\mathbf{k}+\mathbf{q}})^*  ( X_{ag}^{\mathbf{k}})^*   X_{jg}^{\mathbf{k}+\mathbf{q}}.
\end{split}
\end{equation}

In our implementation, we select the interpolation points once at the beginning of SCF based on the molecular orbitals of the initial SCF guess. 
We evaluate both the exchange energy (\cref{eq: oo energy}) and the orbital gradient (\cref{eq: gradient of ooK}) self-consistently with the fixed set of interpolation points. 
{After evaluating the \textit{oo} and \textit{ov} blocks of the exact-exchange matrix, we project the result back into the full AO space, as in the occ-RI-K algorithm, \cite{manzer2014efficient}
\begin{equation} \label{eq: occ ri k projection}
\begin{split}
K_{\mu\nu}^{ \mathbf{k}} \simeq
&\sum_{i\sigma}
S_{\mu\sigma}^{\mathbf{k}}  
C_{\sigma i}^{\mathbf{k}}  
K_{i\nu}^{\mathbf{k}} \\
& + \sum_{i\sigma}
(K_{i\mu}^{\mathbf{k}})^*
  (C_{\sigma i}^{\mathbf{k}})^*
  S_{\sigma\nu}^{\mathbf{k}} \\
& - \sum_{ij} \sum_{\sigma\lambda}
S_{\mu\sigma}^{\mathbf{k}}
  C_{\sigma i}^{\mathbf{k}}
  K_{ij}^{\mathbf{k}}
  (C_{\lambda j}^{\mathbf{k}})^*
  S_{\lambda\nu}^{\mathbf{k}},
\end{split}
\end{equation}
where $S_{\mu\nu}^{\mathbf{k}}$ is the AO overlap matrix (not to be confused with the THC metric) and $C_{\mu i}^{\mathbf{k}}$ is the coefficient matrix. 
We also discarded the virtual-virtual block contribution to the exchange matrix.
We partition the unpruned atom-centered grid $\{ \mathbf{r}_g \}$ into batches. 
Batch-dependent matrices, including $X_{\mu g}^{\mathbf{k}}$ and $B_{Zg}^{\mathbf{q}}$, can be recomputed on-the-fly as needed.
The contraction details can be found in \cref{alg:thc-df-oo-k}.
}

\begin{algorithm}[H]
\caption{THC-DF-oo-K algorithm}
\label{alg:thc-df-oo-k}
\begin{algorithmic}
  \State Form $X_{\mu g}^{\mathbf{k}}$ (\cref{eq: collocation matrix def} and \cref{eq: CGTOs on grid}) $ \hfill \mathcal{O}(N_k N N_g)$
  \State Select $\{ \mathbf{r}_P \}$ through pivoted Cholesky using SCF MOs guess.
  \State Form $X_{\mu P}^{\mathbf{k}}$ (\cref{eq: collocation matrix def} and \cref{eq: CGTOs on grid})  $ \hfill \mathcal{O}(N_k N N_{\text{ISDF}})$
  \State Evaluate $(Z^{\mathbf{q}} | Y^{-\mathbf{q}})^{-1/2}$ and $(Z^{\mathbf{q}}|\mathbf{r}_g)$
  \State Form $B_{Z g}^{\mathbf{q}}$  (\cref{eq: normalized aux pot on grid}) \hfill  $\mathcal{O}( N_k N_{\text{aux}}^2 N_g ) $
  \While{SCF}
    \State $X_{iP}^{\mathbf{k}} \leftarrow \sum\limits_{\mu} C_{\mu i}^{\mathbf{k}}   X_{\mu P}^{\mathbf{k}}$ \hfill $\mathcal{O}(N_k N_{\text{occ}} N N_{\text{ISDF}})$
    \State $X_{ig}^{\mathbf{k}} \leftarrow \sum\limits_{\mu} C_{\mu i}^{\mathbf{k}}   X_{\mu g}^{\mathbf{k}}$ \hfill $\mathcal{O}(N_k N_{\text{occ}} N N_g)$
    \State Form $S_{KL}^{[oo],\mathbf{q}}$ (\cref{eq: oo-ISDF metric}) \hfill $\mathcal{O}( N_k N_{\text{occ}} N_{\text{ISDF}}^2)$
    \State Pseudoinverse of $S_{KL}^{[oo], \mathbf{q}}$ \hfill $\mathcal{O}(N_k N_{\text{ISDF}}^3)$
    \State Form $D_{PZ}^{[oo],\mathbf{q}}$ and $M_{PQ}^{[oo],\mathbf{q}}$ (similar to \cref{alg:M build THC-DF-AO-K})

    \State $K_{\mu i}^{\mathbf{k}} \leftarrow -\sum\limits_{j, \mathbf{q}} \sum\limits_{P,Q} (X_{\mu P}^{\mathbf{k}})^*   X_{jP}^{\mathbf{k+q}}   M_{PQ}^{[oo],\mathbf{q}}   (X_{jQ}^{\mathbf{k+q}})^*   X_{iQ}^{\mathbf{k}} $
    \State \hfill $\tilde{\mathcal{O}}(N_k N_{\text{occ}} N_{\text{ISDF}} (N + N_{\text{ISDF}}) )$
    \Statex $\triangleright$ Contribution from the $\mathbf{M}^{[oo], \mathbf{q}}$ response
    \State $N_{Pg}^{[oo], \mathbf{k}} \leftarrow \sum\limits_{Z} \sum\limits_{\mathbf{q}} D_{PZ}^{[oo], \mathbf{q}}   (B_{Zg}^{\mathbf{q}})^*  \left[\sum_j X_{jP}^{\mathbf{k}+\mathbf{q}}   (X_{j g}^{\mathbf{k}+\mathbf{q}})^* \right]$ 
    \State \hfill $\tilde{\mathcal{O}}(N_k N_{\mathrm{ISDF}} N_{\mathrm{aux}} N_g)$
    \State $ K_{\mu i}^{\mathbf{k}} += \sum\limits_{P, g} 
    (X_{\mu P}^{\mathbf{k}})^*   N_{Pg}^{[oo], \mathbf{k}}   X_{i g}^{\mathbf{k}} $ \hfill $\mathcal{O}(N_k N_{\mathrm{occ}} N_{\mathrm{ISDF}}(N_g + N))$
    \State $K_{\mu i}^{\mathbf{k}} += \sum\limits_{P, g} 
    (X_{\mu g}^{\mathbf{k}})^*   (N_{Pg}^{[oo], \mathbf{k}})^*   X_{iP}^{\mathbf{k}} $ \hfill $\mathcal{O}(N_k N_{\mathrm{occ}} N_g (N_{\mathrm{ISDF}} + N))$
    \State 
    Update $K_{\mu\nu}^{\mathbf{k}}$ using \cref{eq: occ ri k projection}. \hfill $\mathcal{O}(N_k N^2 N_{\text{occ}})$
  \EndWhile
\end{algorithmic}
\end{algorithm}

\section{Results and Discussion} \label{sec: Results}

All developments reported here are implemented in a development version of Q-Chem with a periodic-boundary-condition extension, QC-PBC. \cite{epifanovsky2021software}
Unless otherwise noted, the screening thresholds for real-space lattice sums and reciprocal-space integrals are both set to $10^{-12}$ in all timing benchmarks.
The pseudoinverse threshold for the metric matrix $S_{PQ}^{\mathbf{q}}$ is set to $10^{-10}$.
Coulomb interactions are evaluated using the recently developed all-electron periodic Fourier-Transformed Coulomb method. \cite{dinh2026efficient}
For all Hartree-Fock (HF) calculations in the timing and accuracy benchmarks, we use the converged PBE density matrix as the initial guess.
We use the same unpruned atom-centered grid to compute the 2e3c DF integral numerically and to select ISDF points.
The standard SG-1 \cite{gill1993standard} quadrature grid is used to evaluate the VV10 non-local correlation. \cite{vydrov2010nonlocal}
We collect all timing benchmarks on 56-core Intel Xeon Platinum 8480CL processors using 32 threads.

\subsection{THC-DF accuracy} \label{sec: THC-DF accuracy}

To evaluate the accuracy of the THC algorithm, we perform HF calculations on simple solids using the def2 basis sets \cite{weigend2005balanced} and the corresponding J/K-fitting auxiliary basis sets. \cite{weigend2006accurate}
All reported energy differences are relative to converged energies obtained with the DF algorithm using the same auxiliary fitting basis.
Two sources of error cause the THC methods to deviate from the DF methods.
The first error is the numerical evaluation of the DF integral (\cref{eq: 2e3c factorization}). 
This error depends on the unpruned atom-centered grid $\{ \mathbf{r}_g \}$ used in the THC algorithm and can be reduced by using a denser grid.
The second error arises from fitting the pair density with interpolation vectors in THC (\cref{eq: ao product approximation}). 
It can be reduced by adding more interpolation points.
Ultimately, the ill-conditioned metric matrix $\mathbf{S}_{PQ}^{\mathbf{q}}$ limits fitting accuracy. 
We find that a pseudoinverse threshold of $10^{-10}$ is a balanced choice that yields accurate and numerically stable SCF energies.

\begin{figure*} [t]
    \includegraphics[width=\textwidth]{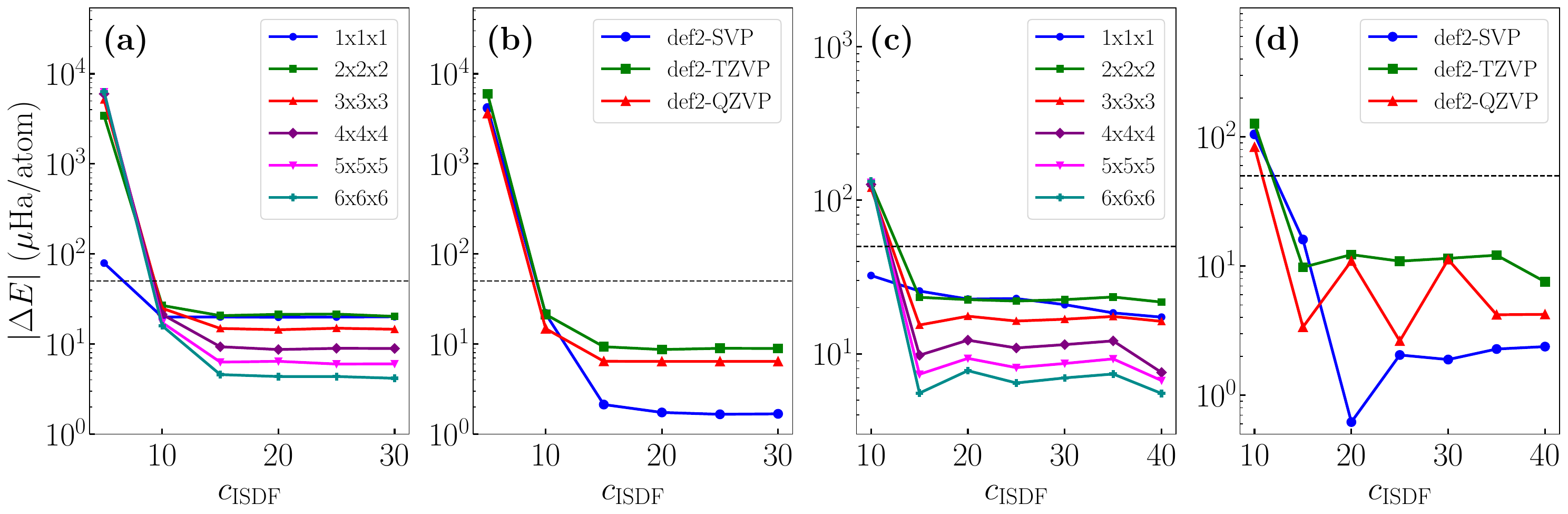}
    \captionsetup{width=\textwidth, justification=justified, singlelinecheck=false}
    \caption{ Absolute differences in converged HF energy per atom for crystalline Si as a function of $c_{\text{ISDF}}$, with the DF-K algorithm as the reference.
    Panels \textbf{(a)} and \textbf{(b)} show results for THC-DF-AO-K algorithm, and panels \textbf{(c)} and \textbf{(d)} show results for THC-DF-oo-K algorithm.
    The energy differences are presented as a function of $c_{\text{ISDF}}$ for different \textbf{(a)}, \textbf{(c)} $\mathbf k$-point meshes and \textbf{(b)}, \textbf{(d)} basis sets.
     The $\mathbf k$-point mesh sweep uses the def2-TZVP basis set, while the basis-set sweep uses a 4$\times$4$\times$4 $\mathbf k$-point mesh.
     The dashed line indicates an energy difference of 50~$\mu$Ha/atom.
    }
    \label{fig: Si THC-DF-AO-K accuracy}
\end{figure*}

In \cref{fig: Si THC-DF-AO-K accuracy}, we show the absolute energy difference as a function of $c_{\text{ISDF}}$ at various $\mathbf k$-point meshes and basis sets.
At \(c_{\text{ISDF}} = 15\), both THC algorithms yield energies that differ from the DF reference by less than 50~$\mu$Ha/atom.
This value of $c_{\text{ISDF}}$ is independent of the basis set size or the $\mathbf k$-point mesh. 
Similar numerical behavior is also observed for the AlN crystal and is presented in \cref{sec: AlN THC-DF accuracy}.
The $c_{\text{ISDF}}$ value for adequate accuracy in this work is significantly less than the previously reported $c_{\text{ISDF}}^{[nn]} = 25$ for THC-AO-K and $c_{\text{ISDF}}^{[oo]} = 50$ for THC-oo-K in the GPW framework. \cite{rettig2023even}
This difference is likely from using pivoted Cholesky decomposition instead of CVT for interpolative point selection.

In \cref{fig: Si accuracy vs grid}, we show that for a fixed value of $c_{\text{ISDF}} = 15$, the energy difference can be made smaller as more radial and angular grid points are included in the unpruned grid.
In \cref{fig: Si supercell accuracy} and \cref{fig: Si sc222 k222 accuracy}, we demonstrate that desirable accuracy can also be achieved for larger computational unit cells at the same range of $c_{\text{ISDF}}$ values. 
After $c_{\text{ISDF}} = 15$, we see that the HF energy differences mostly remain the same, and the minor fluctuations are smaller than the accuracy threshold of 50~$\mu$Ha/atom.
Using an excessive $c_{\text{ISDF}}$ value in THC algorithms is generally not recommended, since it does not improve accuracy beyond a certain point and makes the metric matrix (\cref{eq: AO-ISDF metric} and \cref{eq: oo-ISDF metric}) more ill-conditioned, making it harder for gradient-based optimizers to converge tightly in SCF.~\cite{lee2020systematically}
We emphasize that $N_{\text{ISDF}}^{[oo]}$ is proportional to $N_{\text{occ}}$ in THC-DF-oo-K.
Thus, for Si calculation with def2-QZVP basis set ($N = 140$, $N_{\text{occ}}$ = 14), $N_{\text{ISDF}}^{[oo]}$ required to obtain accurate energy is only slightly larger than $N$! 
In THC-DF-oo-K, the interpolation points are selected based on the initial guess MOs and fixed throughout. 
However, in our experience, the converged energy does not vary significantly across different guesses.

Overall, we recommend using $c_{\text{ISDF}} = 15-20$ for both THC algorithms and an atom-centered grid with 72 radial shells and 302 Lebedev angular points per shell, or a denser grid, to obtain accurate SCF energies.
We note that this recommended grid is used both for the numerical evaluation of the 2e3c DF integral and for the THC decomposition.
For hybrid DFT calculations, typically only a fraction of the exact exchange is included.
The energy differences, therefore, are expected to be smaller than those shown here.
Furthermore, for relative-energy calculations, error cancellation can further reduce THC errors.

\subsection{THC-DF computational scaling} \label{sec: THC-DF scaling}

\begin{figure} [H]
    \centering
    \includegraphics[width=0.75\linewidth]{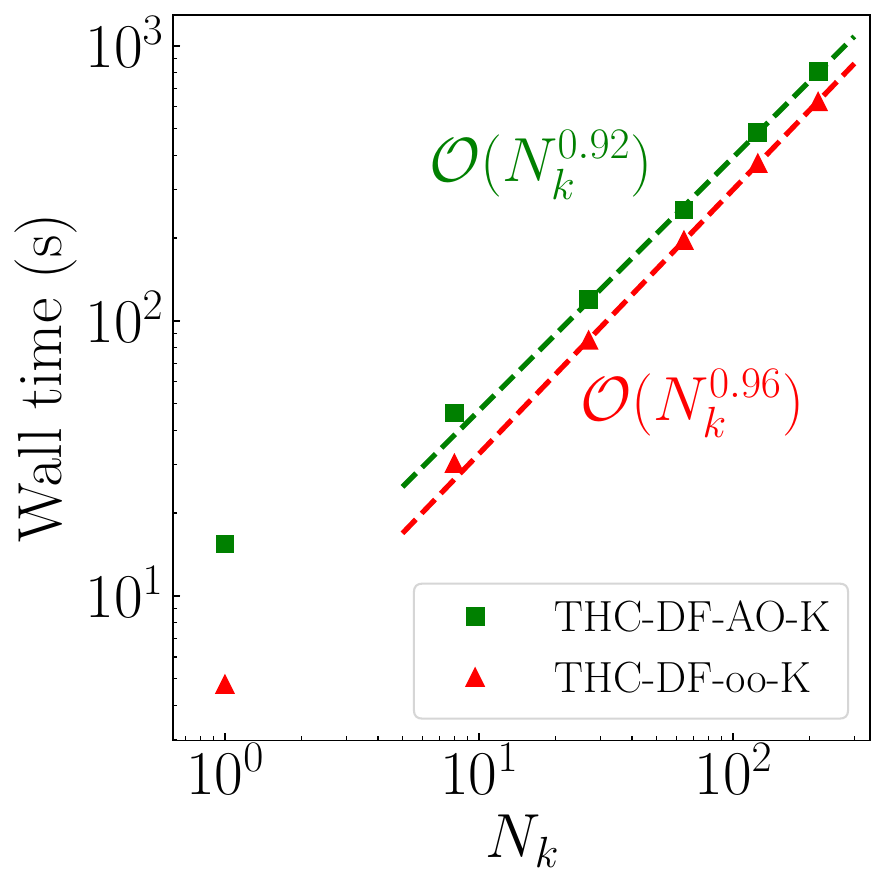}
    \caption{Computational scaling of the THC-DF-AO-K and THC-DF-oo-K algorithms with $\mathbf k$-point mesh size for Si crystal using the def2-QZVP basis set. The total wall time (s) is calculated as the initialization time plus ten times the average time per SCF iteration.}
    \label{fig:Si timing vs kmesh}
\end{figure}

In \cref{fig:Si timing vs kmesh}, we investigate the computational scaling of both THC algorithms as a function of the number of $\mathbf k$-points.
We use the default $\omega = 0.5$ and $c_{\text{ISDF}} = 15$ in all algorithms and the auxiliary function potential, $B_{Zg}^{\mathbf{q}}$, is assumed to be computed once in all calculations presented here.
We calculate the reported time as the total initialization time plus ten times the average time per iteration, assuming ten SCF cycles.
The initialization time for both algorithms includes ISDF point selection and contracted GTOs (CGTOs) evaluation on atom-centered grids.
The $\mathbf{M}$-matrix is built once at the beginning of SCF for THC-DF-AO-K and at each SCF step in THC-DF-oo-K.
$\mathbf{M}$ construction is a major computational bottleneck in the THC-DF-AO-K algorithm but is amortized by cheaper SCF time per iteration.
Therefore, if SCF takes more than 10 cycles, THC-DF-AO-K will be more favorable than what is shown in \cref{fig:Si timing vs kmesh} and vice versa.
Both THC-K algorithms achieve $\mathcal{O}(N_k)$ scaling at a relatively small 3$\times$3$\times$3 $\mathbf k$-point mesh and are suitable for use with dense $\mathbf k$-point mesh simulations.

\begin{figure}[H]
    \includegraphics[width=0.75\linewidth]{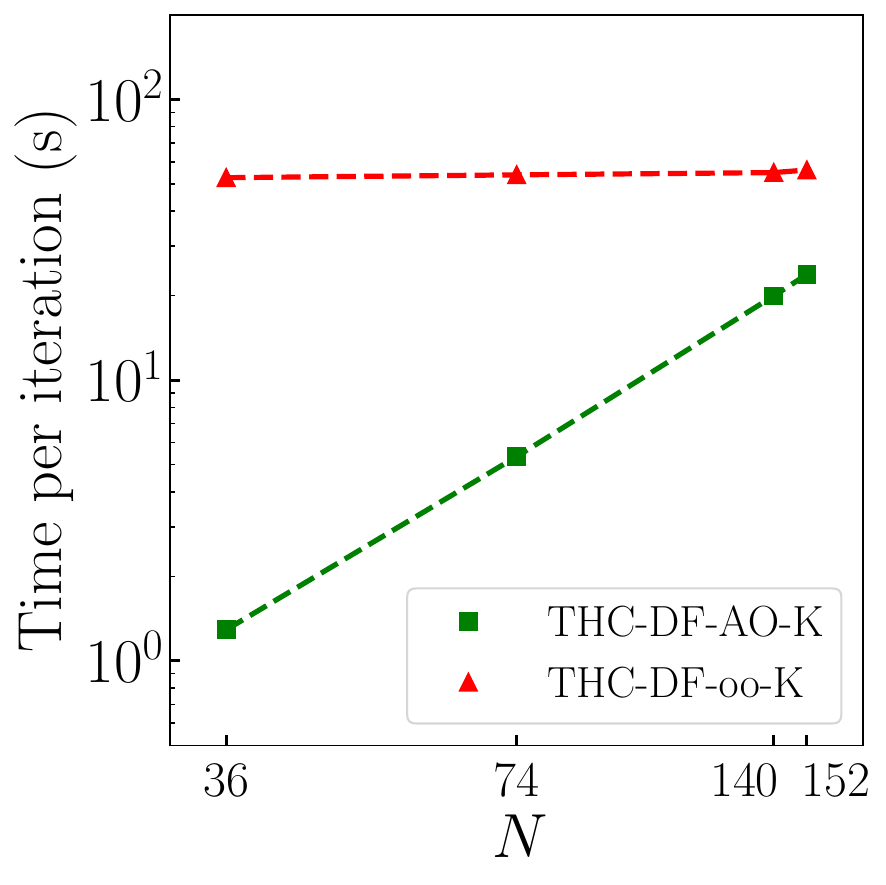}
    \captionsetup{width=\linewidth, justification=justified, singlelinecheck=false}
    \caption{Time per SCF iteration for the THC-DF-AO-K and THC-DF-oo-K algorithms as a function of basis-set size for Si crystal using a 6$\times$6$\times$6 $\mathbf k$-point mesh. 
    We use def2-SVP, def2-TZVP, def2-QZVP, and def2-QZVPD basis sets.}
    \label{fig: Time per iteration vs N}
\end{figure}

In \cref{fig: Time per iteration vs N}, we present the time per iteration as a function of the basis set size for THC algorithms.
The $\mathbf k$-point mesh in the calculation is 6$\times$6$\times$6.
Here, we assume that the auxiliary function potential, $B_{Zg}^{\mathbf{q}}$, and the CGTOs on the grid, $\phi_{\mu}^{\mathbf{k}}(\mathbf{r}_g)$, are computed once and cached in memory and are not included in the per-iteration runtime. 
Since $N_{\text{ISDF}}$ is independent of $N$ in THC-DF-oo-K, only MO transformations of $X_{\mu P}^{\mathbf{q}}$ and $X_{\mu g}^{\mathbf{q}}$ are dependent on the basis set size, $N$. 
These steps, which scale as $\mathcal{O}(N_{\text{occ}}   N   N_g + N_{\text{occ}}   N   N_{\text{ISDF}})$, have significantly smaller prefactors than other cubic scaling steps. 
Furthermore, $N_{\text{aux}}$ is unchanged as one goes from the def2-SVP basis to the def2-QZVPD basis.
Therefore, time per iteration for THC-DF-oo-K stays flat as the basis size increases.
For the THC-DF-AO-K algorithm, the required number of interpolation points is proportional to $N$, so time per iteration increases as $N$ increases.
In general, THC-DF-oo-K becomes increasingly favorable as the basis set grows.

In \cref{fig: memory vs kmesh}, we present the estimated static memory for DF algorithms and THC algorithms.
For the DF-K algorithm, the memory bottleneck comes from the three-center integral $(Z^{-\mathbf{q}} | \mu^{-\mathbf{k}} \nu^{\mathbf{k} + \mathbf{q}})$, which scales as $\mathcal{O}(N^2   N_{\text{aux}}   N_k^2)$.
For THC algorithm, the memory-intensive quantities are $M_{PQ}^{\mathbf{q}}$ ($\mathcal{O}(N_{\text{ISDF}}^2   N_k)$) and CGTOs on interpolation points $\phi_{\mu}^{\mathbf{q}}(\mathbf{r}_P)$ ($\mathcal{O}(N   N_{\text{ISDF}}   N_k)$). We note that the auxiliary potentials on the atom-centered grid, $B_{Zg}^{\mathbf{q}}$, and CGTOs on parent grid points $\phi_{\mu}^{\mathbf{k}}(\mathbf{r}_g)$ can also require significant memory, but these quantities can be recomputed when needed by batching over blocks of $\{\mathbf{r}_g\}$ and are not considered in the static memory.
All THC algorithms scale as $\mathcal{O}(N_k)$ in memory and can be used in dense $\mathbf k$-point mesh simulations. 
In THC-DF-oo-K, we have $N_{\text{ISDF}}^{[oo]}$ being proportional to $N_{\text{occ}}$, leading to insignificant memory footprint from $\mathbf{M}$.

Overall, we recommend the THC-DF algorithm for medium/dense $\mathbf k$-point mesh simulations. 
The THC-DF-oo-K algorithm is preferable when the calculation requires a high-quality basis set and memory is a limiting factor, such as on a GPU.

\subsection {Comparison against other exact exchange algorithms}

To assess the performance of the THC algorithms, we compare our all-electron THC-DF-K approach with other exact exchange algorithms that do not use THC on the Si crystal and MgO slab.
Specifically, we benchmark against the periodic range-separated Gaussian density fitting (RSGDF) in PySCF (2.14.0) \cite{sun2026python, ye2021fast, ye2021tight}, our GPW-based occ-RI-K algorithm \cite{lee2022faster}, and the adaptively compressed exchange (ACE) algorithm \cite{lin2016adaptively} implemented in Quantum ESPRESSO 7.6 (QE). \cite{giannozzi2017advanced}
In addition, we include timings for our QC-PBC implementation of the RSGDF algorithm with and MO-based exact exchange build, which we call DF-MO-K.

We selected systems to distinguish the effects of basis set size and simulation cell volume on computational cost. 
For plane-wave-based algorithms, the computational cost depends on the number of plane waves, which scales linearly with the cell volume at a fixed kinetic-energy cutoff.
In contrast, the real-space computational costs of range-separated all-electron algorithms, including THC and DF, are independent of the simulation-cell volume and can be controlled through the range-separation parameter $\omega$.
For the GPW-based occ-RI-K algorithm, we use the GTH-cc-pVTZ basis set \cite{ye2022correlation} together with GTH-HF-rev pseudopotentials. \cite{hutter2018gth} 
We use kinetic-energy cutoffs of 1000 and 2500 eV for the Si crystal and the MgO slab, respectively. 
The corresponding QE calculations use the same pseudopotentials, with cutoffs of 100 Ry for Si and 400 Ry for MgO.
These choices ensure that the converged energy error due to the PW cutoff is less than 10~$\mu$Ha/atom for all systems considered here.
For all-electron calculations, we use the cc-pVTZ correlation-consistent basis set \cite{dunning1989gaussian} with auxiliary basis sets generated using the AutoAux procedure. \cite{stoychev2017automatic}
All calculations use $32$ OpenMP threads, while QE exact-exchange calculations use 32 MPI ranks.

\begin{figure} [H]
    \centering
    \includegraphics[width=\linewidth]{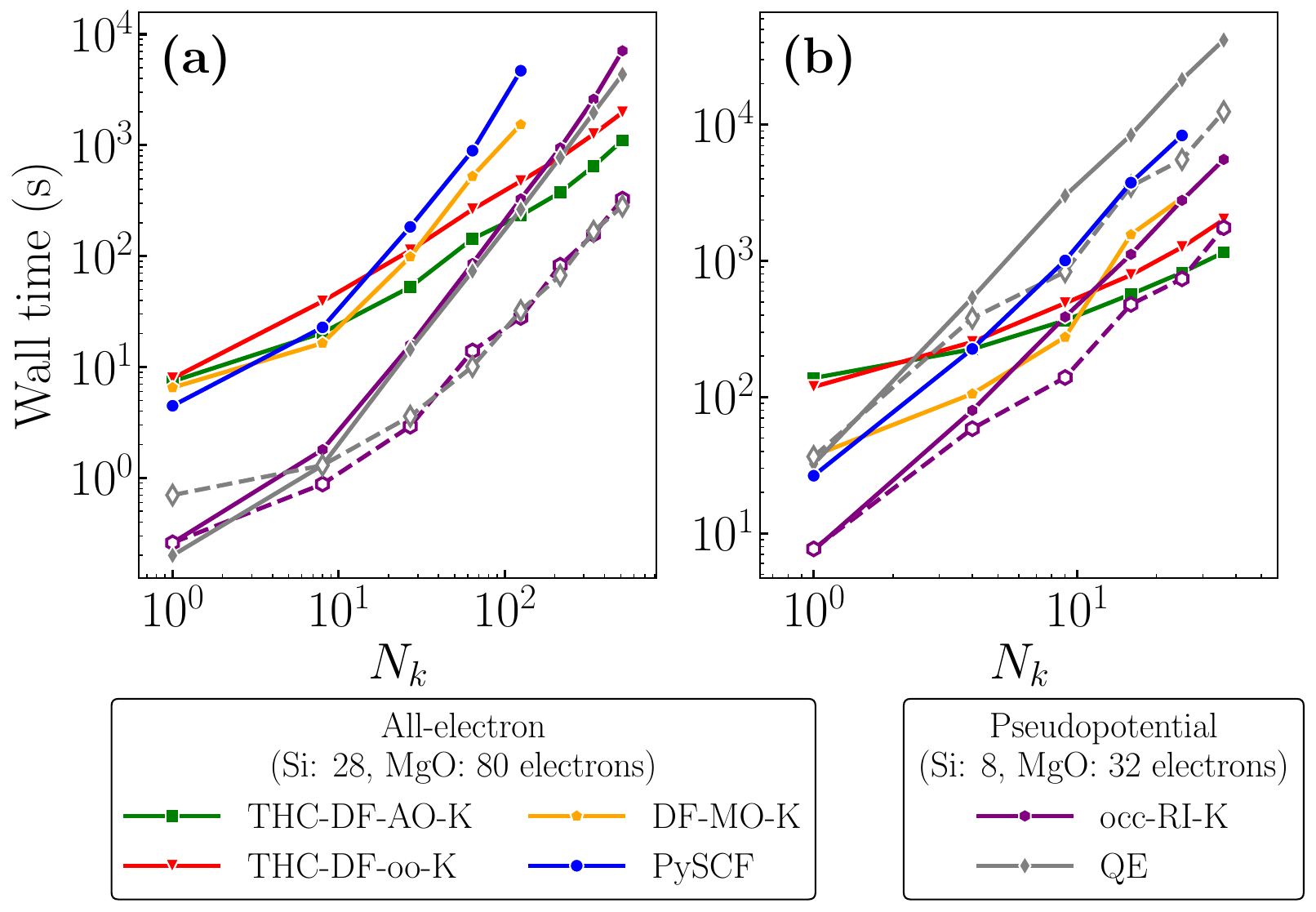}
    \caption{Exact-exchange construction time for different algorithms as a function of the number of $\mathbf k$-points, $N_k$, for \textbf{(a)} Si crystal and \textbf{(b)} MgO slab. 
    Both THC algorithms use the same range-separation parameters, where $\omega = 0.6$ for the Si crystal and $\omega = 0.3$ for the MgO slab.
    The dashed line denotes calculations that use crystal symmetry in constructing the exact-exchange matrix. 
    The reported wall time includes initialization plus total iteration time, assuming 10 iterations. 
    Pseudopotential calculations use GTH-HF-rev pseudopotentials.    }
    \label{fig: k-algs timing comparision}
\end{figure}

In \cref{fig: k-algs timing comparision}, we plot exact-exchange wall time versus the number of $\mathbf k$-points for various algorithms.
The wall time includes initialization time and the total time for 10 iterations. 
In all timings here, we keep integral intermediates in memory and do not recompute them.
Overall, THC algorithms are less competitive for $\Gamma$-point calculations because of the overhead of selecting interpolation points and performing operations on dense atom-centered grids.
However, their favorable $\mathcal{O}(N_k)$ scaling makes THC more competitive than other approaches as the $\mathbf k$-point mesh becomes denser.
For the Si crystal, the crossover with the DF algorithm occurs at around a 3$\times$3$\times$3 $\mathbf k$-point mesh, while the crossover with pseudopotential calculations occurs near 6$\times$6$\times$6. 
For the MgO slab, the crossover with all algorithms occurs at a mesh coarser than 4$\times$4$\times$1.

We find that all-electron algorithms, including THC and DF, are more efficient for systems with large vacuum regions, such as the MgO slab. This advantage arises because PW-based calculations require FFTs over the entire simulation-cell grid, including the vacuum region.
Furthermore, although our THC implementations do not exploit crystal symmetry, they perform comparably to symmetry-aware implementations of occ-RI-K in the GPW framework and ACE in the PW basis on $\mathbf k$-point meshes commonly used in practice ($N_k = \mathcal O(10)$).
Finally, compared to DF, THC generally requires substantially less memory and is therefore expected to be advantageous for large all-electron supercell simulations, particularly when disk I/O is required.

\subsection{Application to band gap of semiconductors/insulators} \label{sec: Application}

\begin{table}[H]
    \centering
    \resizebox{\linewidth}{!}{%
    \begin{tabular}{c c c c c c c}
        \hline
        \hline
        Materials & PBE0 & HSE & $\omega$B97X-V & $\omega$B97M-V & COACH & Exp. \\
        \hline
        \hline
        Si   & 1.78  & 1.15  & 5.08  & 4.45  & 4.82  & 1.23  \\
        SiC  & 2.94  & 2.23  & 6.79  & 6.32  & 6.23  & 2.58  \\
        ZnS  & 4.27  & 3.59  & 8.10  & 7.48  & 7.62  & 3.93  \\
        C    & 6.04  & 5.30  & 10.20 & 9.87  & 9.99  & 5.80  \\
        MgO  & 7.27  & 6.53  & 11.73  & 11.12  & 10.85 & 8.36  \\
        LiCl & 8.63  & 7.88  & 12.84 & 12.13 & 12.12 & 9.94  \\
        LiF  & 12.15 & 11.37 & 16.77 & 16.29 & 16.26 & 15.43 \\
        \hline
        \hline
    \end{tabular}
    }
    \caption{Theoretical and experimental band gaps (eV), ordered by increasing
    experimental band gap. The experimental values are corrected for zero-point renormalization (ZPR). \cite{li2026reaching, engel2022zero, miglio2020predominance}
    All SCF calculations use the def2-QZVP basis set.
    }
    \label{tab:band_gap_assessment}
\end{table}

Using our THC-K methods, we investigate the performance of modern hybrid density functionals in predicting band gaps for prototypical semiconductors, ranging from wide-band-gap to small-band-gap materials.
We correct all experimental band gaps for zero-point renormalization. \cite{li2026reaching, engel2022zero, miglio2020predominance}
We consider both global (PBE0 \cite{adamo1999toward}) and range-separated (HSE, \cite{krukau2006influence} $\omega$B97X-V, \cite{mardirossian2014omegab97x} $\omega$B97M-V, \cite{mardirossian2016omegab97m} COACH \cite{liang2026reaching}) hybrid (RSH) functionals.
The last three functionals are modern, long-range-corrected hybrid functionals originally developed for molecular applications and include $100\%$ long-range Hartree–Fock exchange.
The standard quadrature grid used for the exchange-correlation contribution follows the default recommendation. \cite{dasgupta2017sg2} 
We include the VV10 non-local correlation \cite{vydrov2010nonlocal} self-consistently in all DFT calculations. 
We observe that the self-consistent VV10 contribution changes the band gap by about 0.1--0.2 eV for all materials presented here.
For indirect-band-gap materials, we perform two independent SCF calculations with uniform $\mathbf k$-point meshes (center shifted as needed), ensuring that the conduction band minimum (CBM) and valence band maximum (VBM) are included in the mesh.
We include the Madelung correction in Hartree-Fock exchange throughout. \cite{broqvist2009hybrid}
For functionals with long-range contribution, we extrapolate the band gap value to the thermodynamic limit using $1/N_k$ scaling, from 5$\times$5$\times$5 to 7$\times$7$\times$7 $\mathbf k$-point mesh.

In \cref{tab:band_gap_assessment}, we present the band gap data for materials with a wide range of band gap values, from small-gap semiconductors to wide-gap insulators.
Our all-electron HSE and PBE0 band gaps agree well with previously reported band gap values obtained using GTH pseudopotentials \cite{lee2022faster} and PAW pseudopotentials. \cite{paier2006screened}
We see that HSE performs well for small- to intermediate-gap semiconductors but significantly underestimates the band gaps of wide-band-gap insulators.
PBE0 also underestimates the band gaps of these wide-gap insulators, although to a lesser extent than HSE.
This highlights the need to include long-range exact exchange in wide-band-gap materials where the electronic screening is weaker. \cite{garza2016predicting}
All modern long-range corrected functionals significantly overestimate the band gap because excessive long-range exact exchange fails to capture long-range electronic screening in condensed-phase systems. \cite{lee2022faster, garza2016predicting}
The overestimation is less pronounced in wide-band-gap insulators, where long-range exact exchange is needed because electronic screening is weaker. \cite{yang2023range}
We also observe that both hybrid meta-GGA functionals, COACH and $\omega$B97M-V, perform similarly.

To improve the band gap prediction of hybrid functionals, an established approach is to determine the amount of exact exchange using $\epsilon_{\infty}^{-1}$, \cite{alkauskas2011defect, marques2011density, skone2014self} where $\epsilon_{\infty}$ is the material-specific macroscopic dielectric constant.
For RSH, the short-range exact exchange is fixed while the long-range exact exchange is set to  $\epsilon_{\infty}^{-1}$.
This is physically motivated by the asymptotic behavior of the long-range electronic screening as $-1/(\epsilon_{\infty}|\mathbf{r} - \mathbf{r'}|)$ \cite{gygi1989quasiparticle} in condensed-phase systems.
The dielectric constant $\epsilon_{\infty}$ can be obtained from \textit{ab initio} calculations through the finite-field method \cite{souza2002first} or linear-response theory. \cite{gonze1997dynamical, ferrero2008coupled}
Therefore, the calculation can be carried out in a nonempirical, system-specific manner without the experimental dielectric constant values.
The screening length, or range-separation parameter $\omega$, can also be determined nonempirically through various strategies. \cite{wing2021band, cui2018doubly, skone2016nonempirical}
This approach is known as dielectric-dependent hybrid (DDH) functionals. \cite{zheng2019dielectric, riemelmoser2026dielectric}

In \cref{tab:band_gap_DDH}, 
we demonstrate using the dielectric constant in modern range-separated hybrid calculations for a subset of bulk materials. 
We replace 100$\%$ long-range Fock exchange with material-dependent $1/\epsilon_{\infty}$ for all RSH considered here and add a prefix $\text{DD}$ to all these modified functionals.
{
The long-range contributions include $1/\epsilon_{\infty}$ fraction of exact exchange and $(1- 1/\epsilon_{\infty})$ fraction of PBE long-range exchange.
We note that the modern hybrid functionals considered here lack the semi-local long-range contribution, and using PBE long-range exchange resembles the range-separated DDH functional built on top of a semi-local GGA functional. \cite{skone2016nonempirical} 
}
We obtain the experimental dielectric constants from Ref. \citenum{skone2014self}. 
We retain the original short-range Fock exchange mixture and range-separation parameter from the base functional. 
We see significant improvements in band-gap predictions across all functionals. 
While the band gaps are slightly underestimated for the materials considered, the absolute deviation is significantly smaller than that of the initial parent functionals.
Further improvements can be made by choosing material-specific range-separation parameters. \cite{wing2021band} 
Overall, by capturing the effective electronic screening of long-range exact exchange, we can significantly improve the accuracy of hybrid functionals in band-gap prediction.

\begin{table} [H]
    \centering
    \resizebox{\linewidth}{!}{
    \begin{tabular}{c c c c c c}
        \hline
        \hline
        Materials & $\epsilon_{\infty}$ & DD-$\omega$B97X-V & DD-$\omega$B97M-V & DD-COACH & Exp. \\
        \hline
        \hline
        Si   & 11.90 & 1.10  & 0.63  & 0.96  & 1.23  \\
        ZnS  & 5.13  & 3.70  & 3.18  & 3.53  & 3.93  \\
        C    & 5.70  & 5.49  & 5.19  & 5.49  & 5.80  \\
        MgO  & 2.96  & 7.51  & 6.99  & 7.02  & 8.36  \\
        LiCl & 2.70  & 9.05  & 8.40  & 8.60  & 9.94  \\
        LiF  & 1.90  & 13.51 & 13.04 & 13.25 & 15.43 \\
        \hline
        \hline
    \end{tabular}
    }
    \caption{Dielectric-dependent range-separated hybrid (RSH) and experimental band gaps (eV), ordered by increasing
    experimental band gap. All SCF calculations use the def2-QZVP basis set.}
    \label{tab:band_gap_DDH}
\end{table}

\subsection{Application to bilayer transition metal dichalcogenides}

Layered van der Waals materials are an important class of materials with interesting electronic and optical properties.  \cite{geim2013van}
They are characterized by strong in-plane covalent bonding and weak interlayer van der Waals interactions.
Interlayer binding energies play a central role in the structural stability and electronic properties of layered materials and have been extensively investigated using first-principles calculations. \cite{saritas2026diffusion, huang2026interlayer, bjorkman2012van, paulicks2026benchmarking, ning2022workhorse}
Here, we examine the performance of modern hybrid functionals in predicting interlayer binding energies for transition metal dichalcogenides (TMDs) MoS$_2$, MoSe$_2$, WS$_2$, and WSe$_2$. 

For all calculations, we use the def2-TZVP basis set \cite{weigend2005balanced} with the corresponding non-relativistic effective core potential (ECP) and a 8$\times$8$\times$1 $\mathbf k$-point mesh.
At each interlayer separation, the counterpoise-corrected interlayer binding energy is calculated from the difference between the bilayer energy and the sum of the two monolayer energies.
The bilayer material is constructed from experimental bulk geometry with 25 $\text{\AA}$ of vacuum.
For all TMDs considered here, we adopt the 2H-like AA' stacking where the two layers are rotated 180$^\circ$ with respect to each other and the metal atom lies directly above the chalcogen atom in the adjacent layer.
This stacking registry has been predicted to be the most stable for these bilayer TMDs. \cite{he2014stacking}

\begin{table}[H]
    \centering
    \begin{tabular}{c c c c c}
        \hline
        \hline
        Materials & $\omega$B97X-V & $\omega$B97M-V & COACH & RPA \\
        \hline
        \hline
        MoS$_2$ & 26.20 & 29.10 & 17.90 & 18.78 \\

        MoSe$_2$ & 26.10 & 29.40 & 19.20 & 18.88 \\

        WS$_2$  & 26.80 & 29.80 & 16.50 & 19.26 \\
        
        WSe$_2$ & 26.50 & 29.80 & 18.00 & 19.28 \\
        \hline
        \hline
    \end{tabular}
    \caption{Interlayer binding energies (meV/\AA$^2$) for different layered materials. RPA interlayer binding energies are obtained from Ref.\citenum{he2014stacking}.}
    \label{tab: binding energy across layered materials}
\end{table}

\begin{figure} [H]
    \centering
    \includegraphics[width=0.75\linewidth]{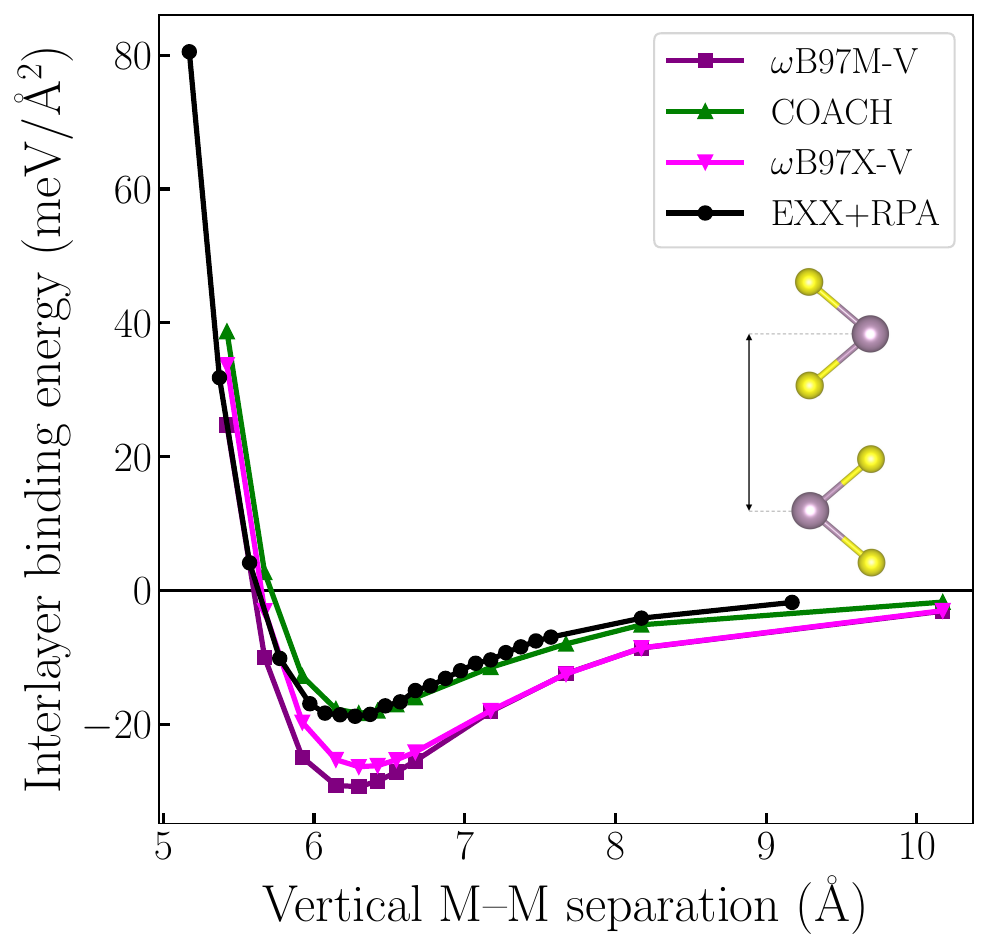}
    \caption{Interlayer binding energy for MoS$_2$ bilayer as a function of the interlayer separation. The RPA interlayer binding energy curve is obtained from Ref.\citenum{he2014stacking}.}
    \label{fig: MoS2 interlayer binding energy curve}
\end{figure}

In \cref{fig: MoS2 interlayer binding energy curve} and \cref{sec: interlayer binding energy}, we present the interlayer binding energy curves as functions of bilayer separation.
Overall, all three functionals predict comparable equilibrium interlayer separations, in close agreement with the RPA reference values.
We summarize the calculated interlayer binding energies in \cref{tab: binding energy across layered materials}, alongside previously reported RPA results. \cite{he2014stacking}
These RPA binding energies are evaluated relative to the bilayer energy at an interlayer separation of $d = 13$~\AA.
Both $\omega$B97M-V and $\omega$B97X-V substantially overbind relative to the RPA reference values, whereas COACH, which incorporates a three-body dispersion contribution through DFT-D4,\cite{caldeweyher2020extension, caldeweyher2019generally} yields binding energies that more closely match the RPA benchmarks.
These examples highlight the need for three-body dispersion correction to obtain accurate binding energies with VV10 non-local correlation.

\subsection{Application to layered perovskite heterostructures}

\begin{figure} [H]
    \centering
    \includegraphics[width=0.5\linewidth]{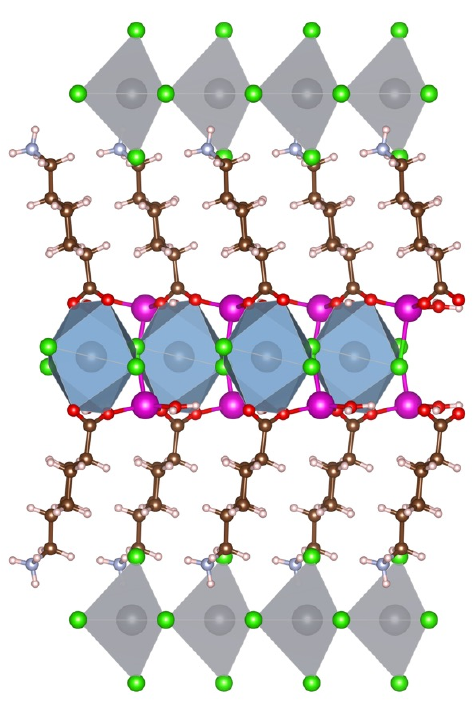}
    \caption{Illustration of the Li-containing layered perovskite heterostructure, based on the crystal structure reported in Ref.~\citenum{robinson2026chemical}.
    {Li atoms are shown in magenta, Pb in gray, Cl in bright green, O in red, N in pale blue, C in brown, and H in pale pink. The gray polyhedra represent Pb coordination environments in the perovskite layers. The blue polyhedra show the coordination environment of Pb in the central intergrowth layer.}
    }
    \label{fig: Li-containing perovskite heterostructure}
\end{figure}

As an illustrative application, we examine the Li-containing layered perovskite heterostructures with a type-II band gap, where band edges are located in the PbCl$_4^{2-}$ perovskite layer and the PbCl$_2$ intergrowth layer. \cite{deshmukh2025tuning}
The Li-containing unit cell was taken from Ref.\citenum{robinson2026chemical} (\cref{fig: Li-containing perovskite heterostructure}) and consists of 136 atoms with the chemical formula Li$_2$(PbCl$_2$)(AMCHC)$_2$(PbCl$_4$)·2H$_2$O, where AMCHC = $^{+}$NH$_3$CH$_2$C$_6$H$_{10}$COO$^{-}$.
All calculations employ the def2-TZVP-2c basis set, \cite{armbruster2006basis} comprising 2652 basis functions per unit cell, together with spin-orbit (SO) ECPs for Pb atoms. \cite{metz2000small} 
This triple-zeta basis includes four additional shells, three p shells and one d shell, on the Pb atom, to provide the flexibility needed for two-component calculations with spin–orbit coupling (SOC).
We include SOC self-consistently, although the band-gap shifts differ only slightly from those obtained with a one-shot SOC correction on the Pb atom.
The VBM and CBM locations are similar to those reported in previous PBE calculations. \cite{robinson2026chemical}
The interpolation points for the calculation in this section are selected using $\textit{batched}$ pivoted Cholesky (\cref{sec: point selection}) to reduce the computational cost.
Furthermore, the points selected for the 1$\times$1$\times$1 $\mathbf k$-point mesh calculation are reused in calculations with larger $\mathbf k$-point meshes.

In \cref{tab: HSE band gap perovskite}, we report the HSE band gap for the Li-containing heterostructure at different $\mathbf k$-point meshes.
We find that the band gap has converged to 2.06 eV at the 2$\times$2$\times$1 $\mathbf k$-point mesh.
Including SO-ECP lowers the CBM, which has Pb p character predominantly, by approximately 0.85 eV, while leaving the VBM with substantial Pb s character mostly unchanged.
This SOC-induced shift is close to  0.88 eV, previously reported at the PBE level. \cite{robinson2026chemical}
Although the HSE band gap exceeds the PBE band gap of 1.4 eV, it remains well below the reported {experimental} optical gap of approximately 3.5 eV. \cite{deshmukh2025tuning}
This example demonstrates the utility of our hybrid DFT implementation for studying the electronic structure of realistic materials.

\begin{table}[H]
    \centering
    \setlength{\tabcolsep}{4pt}
    \resizebox{\linewidth}{!}{%
        \begin{tabular}{@{}cccccc@{}}
            \hline\hline
            $N_k$
            & $1{\times}1{\times}1$
            & $2{\times}2{\times}1$
            & $3{\times}3{\times}1$
            & $3{\times}3{\times}2$
            & $4{\times}4{\times}1$ \\
            \hline\hline
            Band gap (eV) & 2.21 & 2.06 & 2.05 & 2.05 & 2.05 \\
            \hline\hline
        \end{tabular}%
    }
    \caption{Band gap of Li-containing layered perovskite heterostructure
    at various $\mathbf k$-point meshes with def2-TZVP-2c basis set
    and HSE functional.}
    \label{tab: HSE band gap perovskite}
\end{table}

\section{Conclusions} \label{sec: Conclusion}

In this work, we present an efficient numerical scheme for all-electron periodic hybrid-functional calculations based on tensor hypercontraction.
Our proposed scheme for exact-exchange computation scales linearly with the number of $\mathbf k$-points for both initialization and per-iteration time, enabling efficient hybrid DFT calculations in the thermodynamic limit.
Furthermore, the THC-DF-oo-K algorithm reduces the memory requirements of hybrid DFT calculations by fitting only occupied-orbital pair densities using interpolation points.
We show that our approach is competitive with other established implementations of periodic exact exchange on $\mathbf k$-point meshes commonly used in production-level calculations.
Building on this framework, we examine band gap prediction performance on simple bulk materials for modern long-range corrected hybrid functionals.
We show that accounting for the dielectric constant of the materials when including the long-range exact exchange can significantly improve the band gap predictions.
We then assess the performance of modern hybrid functionals on the interlayer binding energy in bilayer TMDs and find that COACH corrects the overbinding tendency in $\omega$B97M-V and $\omega$B97X-V. 
Finally, we perform an illustrative hybrid DFT band gap calculation on a recently reported layered perovskite heterostructure to highlight the utility of our method and implementation.

The procedure used to generate all-electron THC intermediates in this work also provides useful building blocks for accelerating correlated wavefunction methods. \cite{yeh2023low, zhang2026ab} 
Given its favorable $\mathcal{O}(N_k)$ scaling, we have applied this algorithm to studies of electrocatalysis with metallic surfaces \cite{ni2025gaussian} and non-covalent interactions in condensed-phase systems. \cite{robinson2026chemical}
Future work will focus on adapting these algorithms for GPUs and massively parallel architectures to expand the scope of all-electron periodic hybrid DFT simulations.

\section{Data Availability}

All supporting data, plotting scripts, and crystal geometries for this work are available at Ref.~\citenum{isdf_k}.

\section{AI statement}
The authors used ChatGPT (OpenAI, GPT-6) to improve the clarity of the manuscript and Gemini Neon for a critical review. The authors also used Fable 5.1 (Anthropic) to assist with code implementation and optimization. The authors reviewed and edited all AI-assisted content as needed and take full responsibility for the final manuscript.

\begin{acknowledgments}

This work was supported by the Breakthrough Energy Foundation and Samsung Global Research Outreach (GRO) Program.
H.Q.D. thanks members of the Lee group for their support.
H.Q.D. thanks Paul J. Robinson for helping with the layered perovskite heterostructure calculations.
The simulation was performed on the FASRC cluster, supported by the FAS Division of Science Research Computing Group at Harvard University.
This research used resources of the National Energy Research Scientific Computing Center (NERSC), a Department of Energy Office of Science User Facility under Contract No. DE-AC02-05CH11231 using NERSC award DDR-ERCAP0039190.
This work also used the Delta system at the National Center for Supercomputing Applications through allocation CHE250005 from the Advanced Cyber Infrastructure Coordination Ecosystem: Services \& Support (ACCESS) program, which is supported by National Science Foundation grants \#2138259, \#2138286, \#2138307, \#2137603, and \#2138296.

\end{acknowledgments}

\bibliography{reference}
\clearpage
\onecolumngrid

\renewcommand\thesection{S\arabic{section}}
\renewcommand\thesubsection{\thesection.\arabic{subsection}}
\setcounter{section}{0}

\renewcommand{\theequation}{S\arabic{equation}}
\setcounter{equation}{0}
\renewcommand{\thefigure}{S\arabic{figure}}
\setcounter{figure}{0}
\renewcommand{\thetable}{S\arabic{table}}
\setcounter{table}{0}

\makeatletter

\renewcommand{\section}{\@ifstar\rtx@sectionstar\rtx@Supp@section}
\newcommand{\rtx@Supp@section}[1]{
  \refstepcounter{section}
  \par\vspace{2ex}
  {\normalfont\large\bfseries Supplementary Information \thesection.\ #1\par}
  \vspace{1ex}
  \addcontentsline{toc}{section}{Supplementary Information \thesection.\ #1}
}

\providecommand{\theHsection}{S\arabic{section}}
\providecommand{\theHsubsection}{S\arabic{section}.\arabic{subsection}}
\makeatother

\providecommand{\crefname}[3]{}
\providecommand{\Crefname}[3]{}
\crefname{section}{Supplementary Information}{Supplementary Information}
\Crefname{section}{Supplementary Information}{Supplementary Information}

\section{Extra data for the THC-DF accuracy with Si crystalline:} \label{sec: accuracy vs grid}

\begin{figure} [H]
    \centering
    \includegraphics[width=0.4\linewidth]{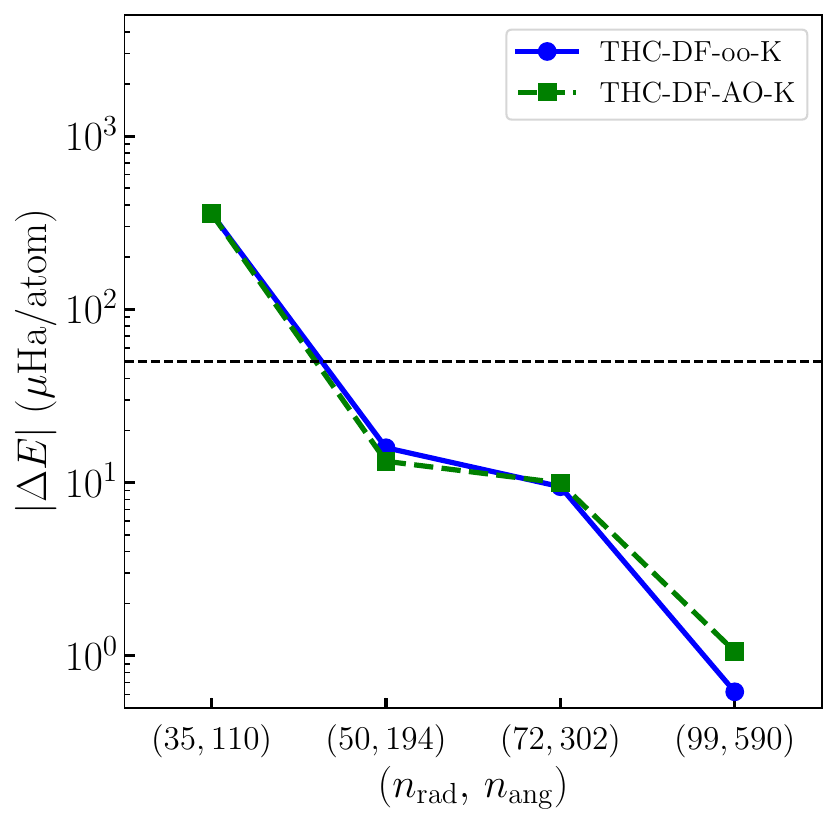}
    \caption{Absolute HF energy difference between the THC- and DF algorithms for crystalline Si using the def2-TZVP basis set, a 4$\times$4$\times$4 $\mathbf k$-point mesh, and various atom-centered grids.}
    \label{fig: Si accuracy vs grid}
\end{figure}

In \cref{fig: Si accuracy vs grid}, we present the absolute difference between converged HF energies obtained using THC and DF algorithms.
We systematically converge the atom-centered grid with finer angular and radial grids.
We set $c_{\text{ISDF}}^{[nn]} = 15$ for THC-DF-AO-K, and $c_{\text{ISDF}}^{[oo]} = 15$ for THC-DF-oo-K, respectively.
For Si crystal with def2-TZVP basis set, the number of interpolation points used in THC-DF-oo-K is about 5 times fewer than those used in THC-DF-AO-K.
In \cref{fig: Si accuracy vs grid}, we observe that the energy difference is systematically improvable by using finer atom-centered quadrature grids.

\begin{figure} [H]
    \centering
    \includegraphics[width=0.8\linewidth]{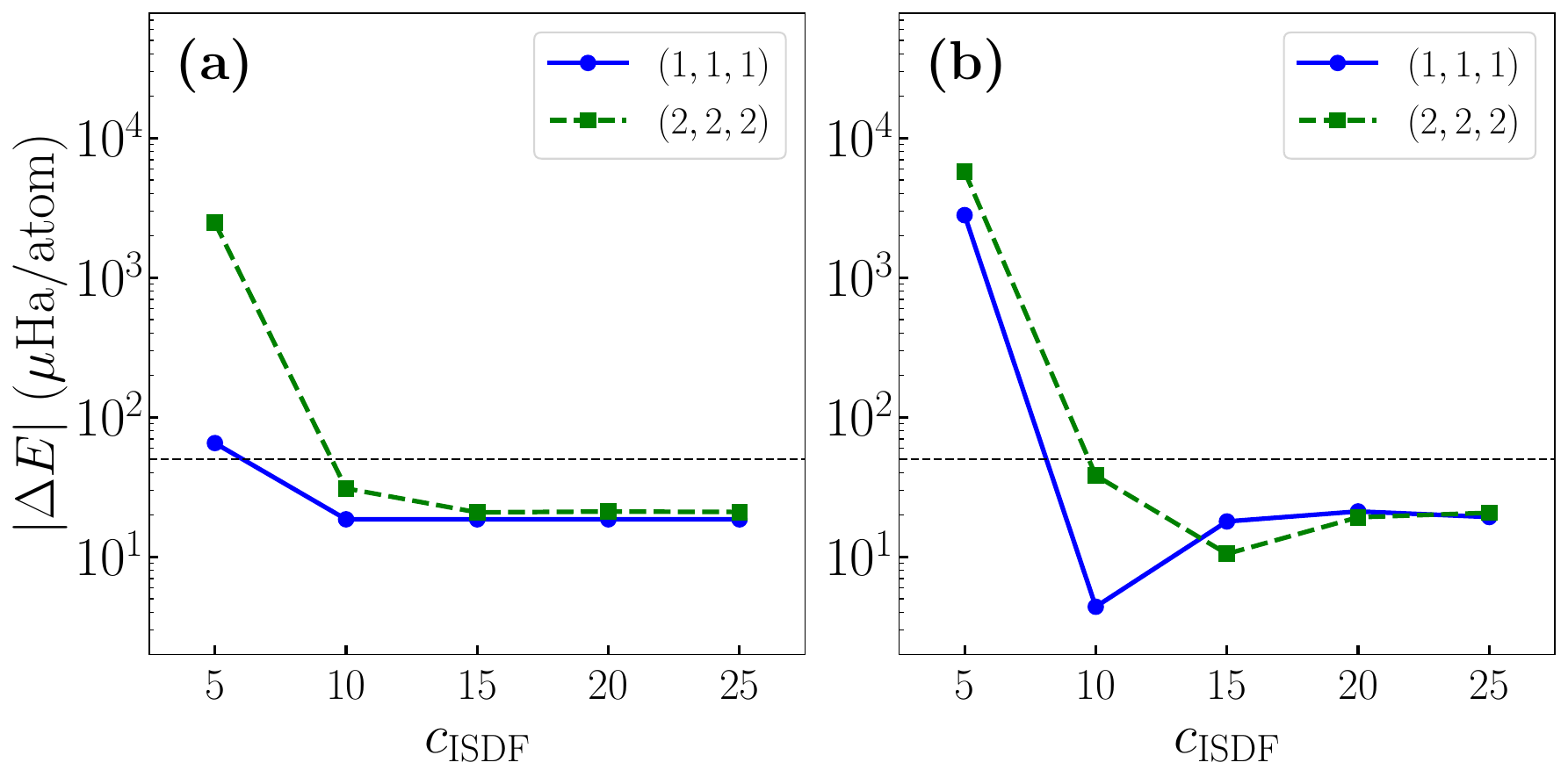}
    \caption{Absolute HF energy difference between the THC- and DF algorithms as a function of $c_{\text{ISDF}}$ value at various supercell level for Si crystal. The $\mathbf k$-point mesh is 1$\times$1$\times$1, and the basis set is def2-SVP.}
    \label{fig: Si supercell accuracy}
\end{figure}

\newpage

\begin{figure} [H]
    \centering
    \includegraphics[width=0.5\linewidth]{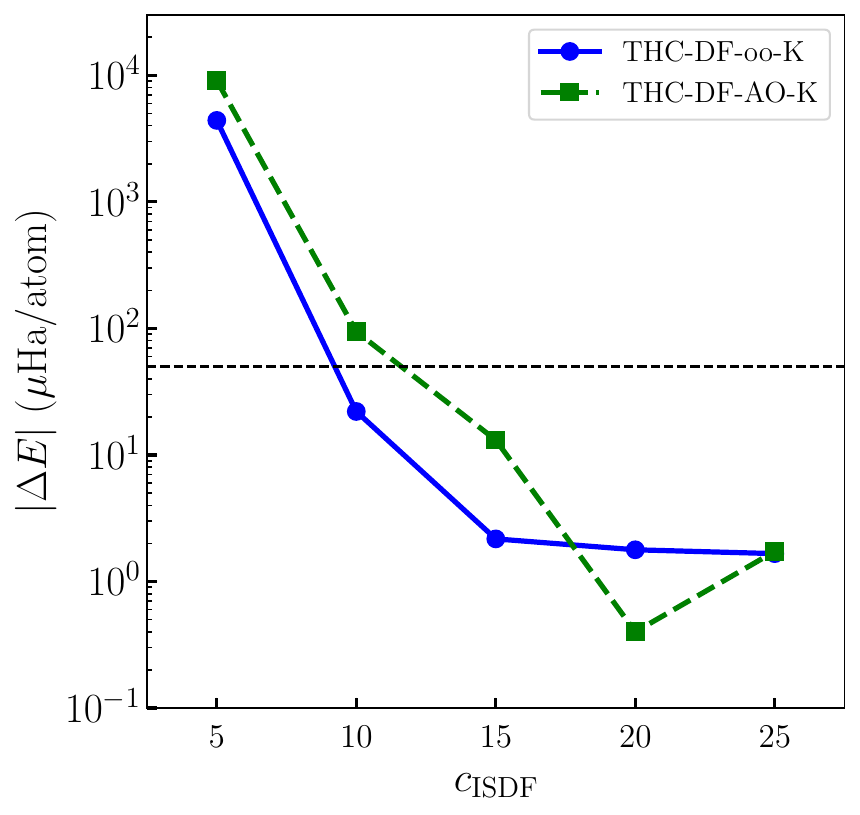}
    \caption{Absolute HF energy difference between DF and THC algorithm as a function of $c_{\text{ISDF}}$ value for (2,2,2) supercell of Si. The $\mathbf k$-point mesh is 2$\times$2$\times$2 and the basis set is def2-SVP.}
    \label{fig: Si sc222 k222 accuracy}
\end{figure}

\newpage

\begin{figure} [H]
    \centering
    \includegraphics[width=0.5\linewidth]{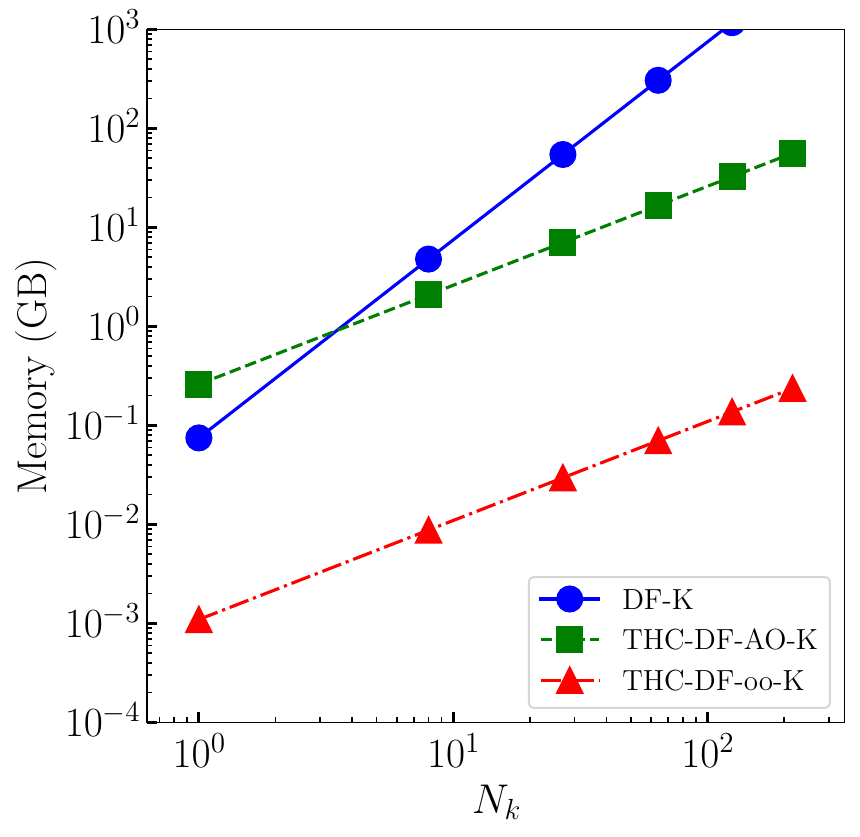}
    \caption{Static memory (GB) required for each algorithm on the Si crystal with the def2-QZVP basis set. For the DF algorithm, the density fitting integral $(Z^{-\mathbf{q}} | \mu^{-\mathbf{k}} \nu^{\mathbf{k} + \mathbf{q}} )$ is needed. For THC algorithm, the THC core tensor $M_{PQ}^{\mathbf{q}}$ and collocation vector $\phi_{\mu}^{\mathbf{k}}(\mathbf{r}_P)$. We note that the CGTOs and the auxiliary potential on the grid can be batched over when forming the THC intermediates.}
    \label{fig: memory vs kmesh}
\end{figure}

\newpage
\section{THC-DF accuracy for the AlN crystal:} \label{sec: AlN THC-DF accuracy}

In this section, we present the THC-DF accuracy as a function of the $c_{\text{ISDF}}$ for the AlN crystal. 
We numerically observe similar energy convergence behavior for both THC-DF-AO-K and THC-DF-oo-K algorithms.
That is, $c_{\text{ISDF}} = 15$ yields adequate accuracy.
The medium atom-centered grid $(75,302)$ is used throughout.
For the $\mathbf k$-point mesh scan, the default basis is def2-TZVP and for the basis set scan, the default $\mathbf k$-point mesh is 4$\times$4$\times$4. 

\begin{figure} [H]
    \centering
    \includegraphics[width=0.8\linewidth]{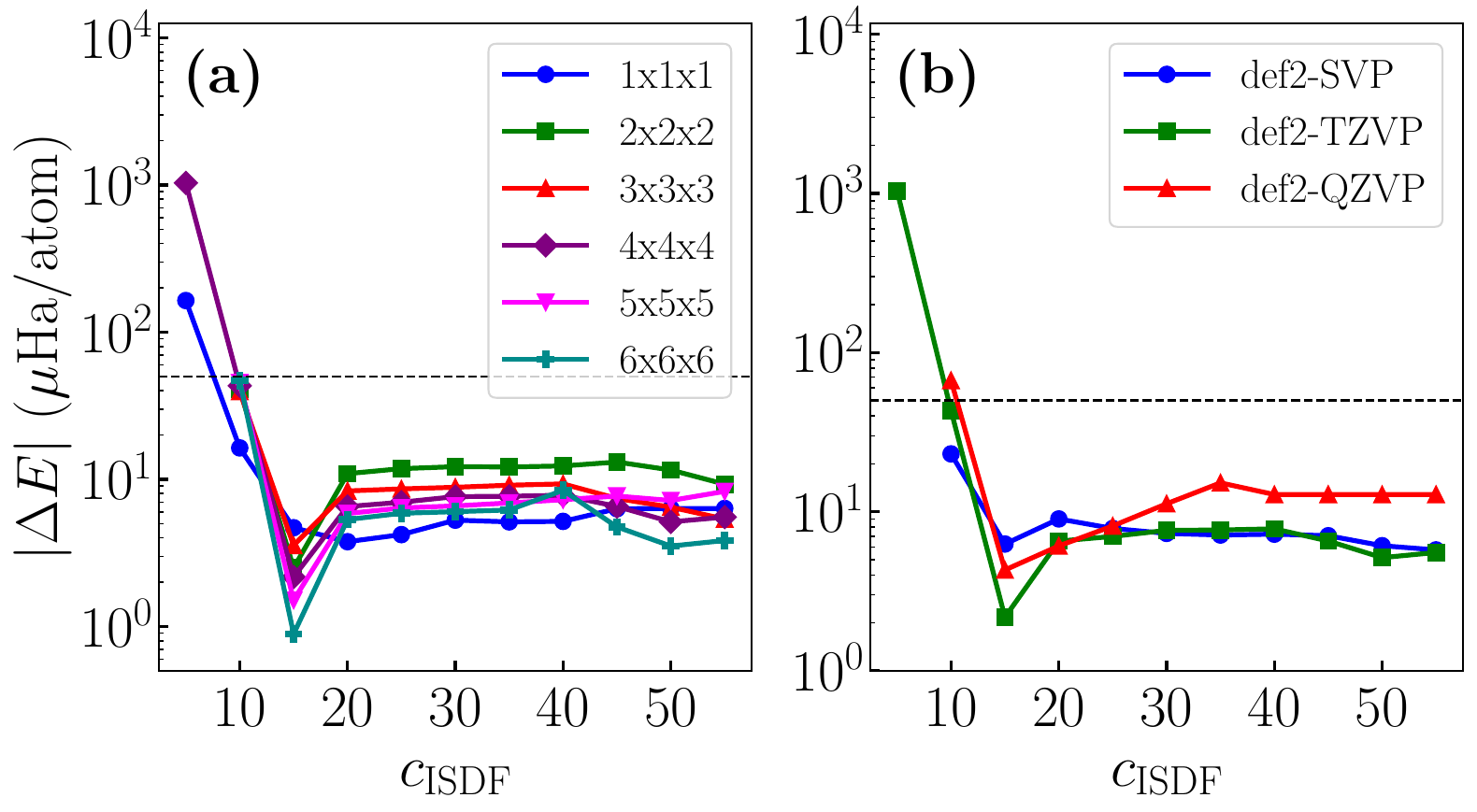}
    \caption{HF energy difference between DF and THC-DF-AO-K algorithm as a function of $c_{\text{ISDF}}$ value at different basis sets and $\mathbf k$-point meshes with AlN crystal. The basis set for $\mathbf k$-point mesh sweep is def2-TZVP and the $\mathbf k$-point mesh for basis set sweep is 4$\times$4$\times$4.}
    \label{fig: AlN accuracy for THC-DF-AO-K algorithm}
\end{figure}

\begin{figure} [H]
    \centering
    \includegraphics[width=0.8\linewidth]{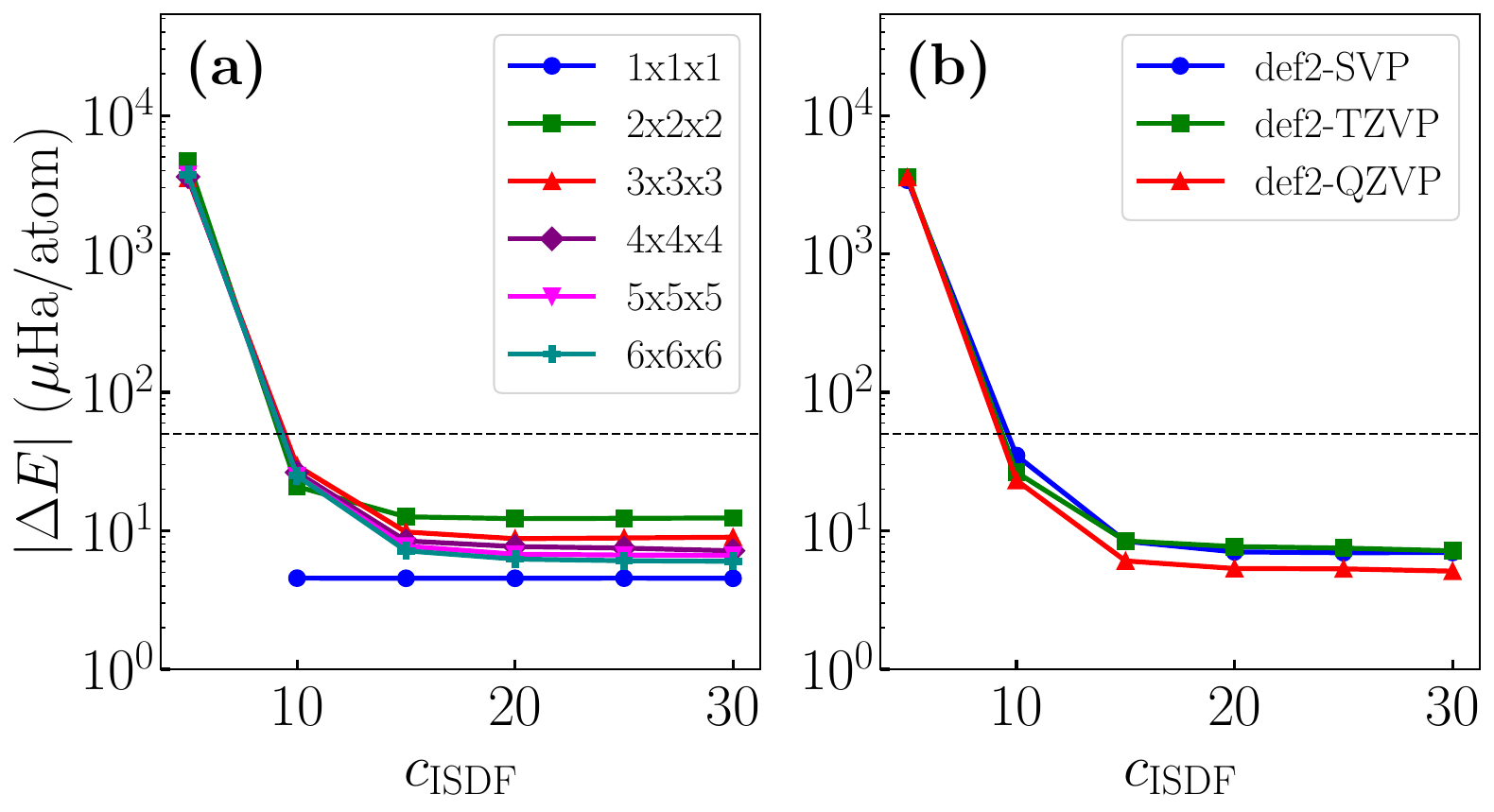}
    \caption{HF energy difference between DF and THC-DF-oo-K algorithm as a function of $c_{\text{ISDF}}$ value at different basis sets and $\mathbf k$-point meshes with AlN crystal. The basis set for $\mathbf k$-point mesh sweep is def2-TZVP and the $\mathbf k$-point mesh for basis set sweep is 4$\times$4$\times$4.}
    \label{fig: AlN accuracy for THC-DF-oo-K algorithm}
\end{figure}

\newpage
\section{Integral screening for evaluating Coulomb potential of auxiliary functions:} \label{sec: integral screening}

Both THC-DF algorithms described in the main text require evaluating the potentials generated by auxiliary functions at real-space grid points. 
Here, we present the error function used in the screening procedure for evaluating \cref{eq: aux pot on grid}. 
Let $Z$ denote an auxiliary shell with total angular momentum $l$ and exponent $\alpha$.
We define $\eta = 1/(1/\alpha + 1/\omega^2)$, where $\omega$ is the range-separation parameter.

The error estimator for the real-space lattice sum is given by
\begin{equation} \label{eq: real-space error expression}
    \epsilon_{\text{SR}}(R) \approx \frac{2\pi R}{\eta}    Q_l   \frac{\Gamma\left(l+\frac{1}{2}, \eta   R^2\right)}{\sqrt{\pi}   R^{l+1}},
\end{equation}
where $Q_l$ is the charge of the auxiliary shell, defined by
\begin{equation} \label{eq: Ql definition}
    Q_l = \left(\frac{2}{\pi}\right)^{3/4} \frac{2^{l}\, \alpha^{\,l/2+3/4}}{\sqrt{(2l-1)!!}}   \sqrt{2l+1}   \left(\frac{\pi}{\alpha}\right)^{3/2} \frac{1}{\alpha^{l}}.
\end{equation}
\noindent
The error estimator for the reciprocal space truncation is given by
\begin{equation} \label{eq: reciprocal space error expression}
    \epsilon_{\text{LR}}(G) \approx 8 \pi G\eta   \frac{4\pi}{G^2}   e^{-G^2/(4 \omega^2)}   |\phi_{Z}^{\text{exact}}(G) |,
\end{equation}
where $\phi_{Z}^{\text{exact}}(G)$ is the exact Analytical Fourier Transform.
For contracted auxiliary shells, we estimate the short-range cutoff using the most diffuse primitive, with exponent $\alpha_{\min}$, and the long-range cutoff using the tightest primitive, with exponent $\alpha_{\max}$.
Given the real- and reciprocal-space screening thresholds, we determine the corresponding cutoffs by binary search and tabulate them for each unique auxiliary shell at the beginning of the SCF.

\newpage
\section{Interlayer binding energy curves:} \label{sec: interlayer binding energy}

\begin{figure} [H]
    \centering
    \includegraphics[width=0.5\linewidth]{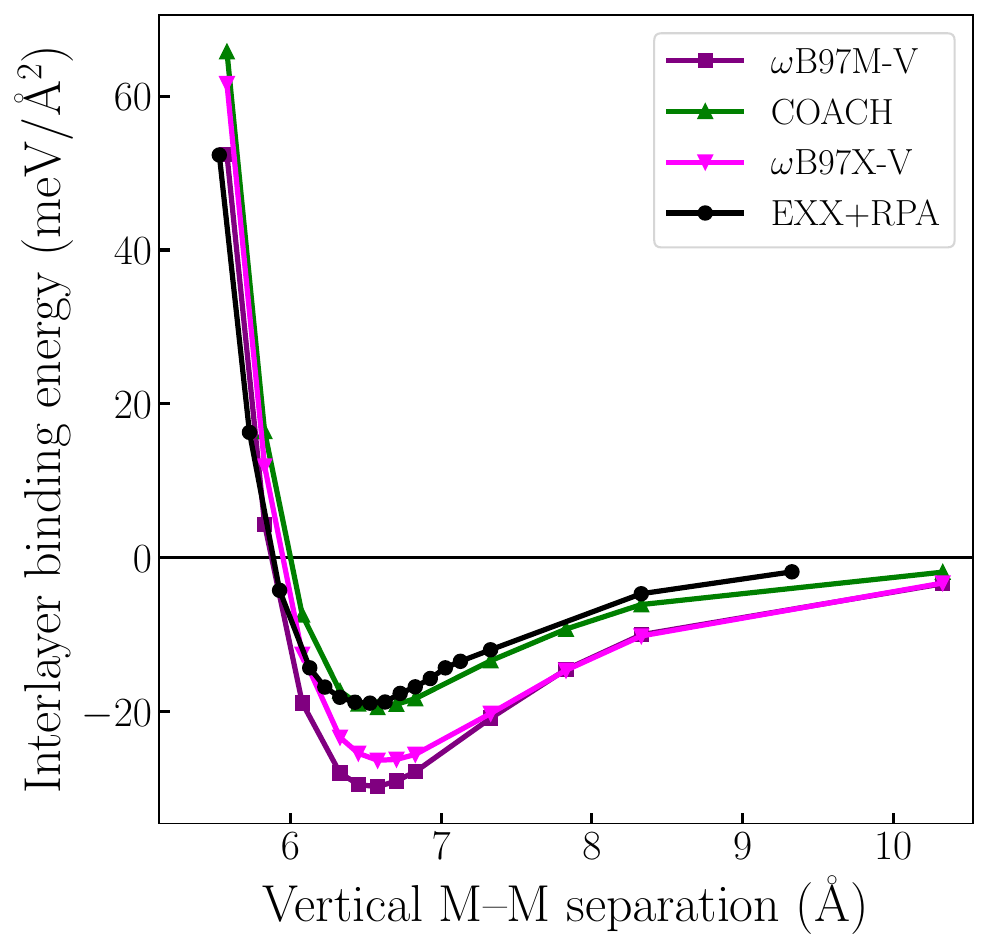}
    \caption{Interlayer binding energy for MoSe$_2$ bilayer as a function of the interlayer separation.}
    \label{fig: MoSe2 interlayer binding energy curve}
\end{figure}

\begin{figure} [H]
    \centering
    \includegraphics[width=0.5\linewidth]{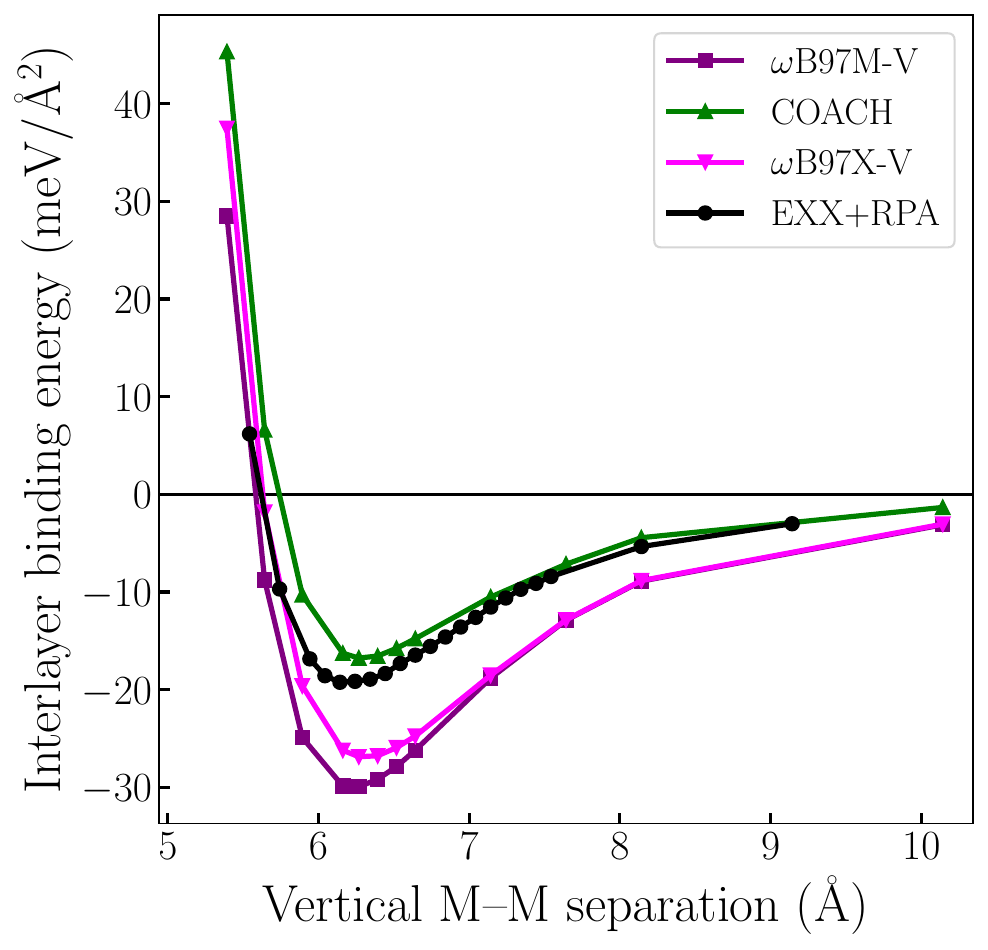}
    \caption{Interlayer binding energy for WS$_2$ bilayer as a function of the interlayer separation.}
    \label{fig: WS2 interlayer binding energy curve}
\end{figure}

\begin{figure} [H]
    \centering
    \includegraphics[width=0.5\linewidth]{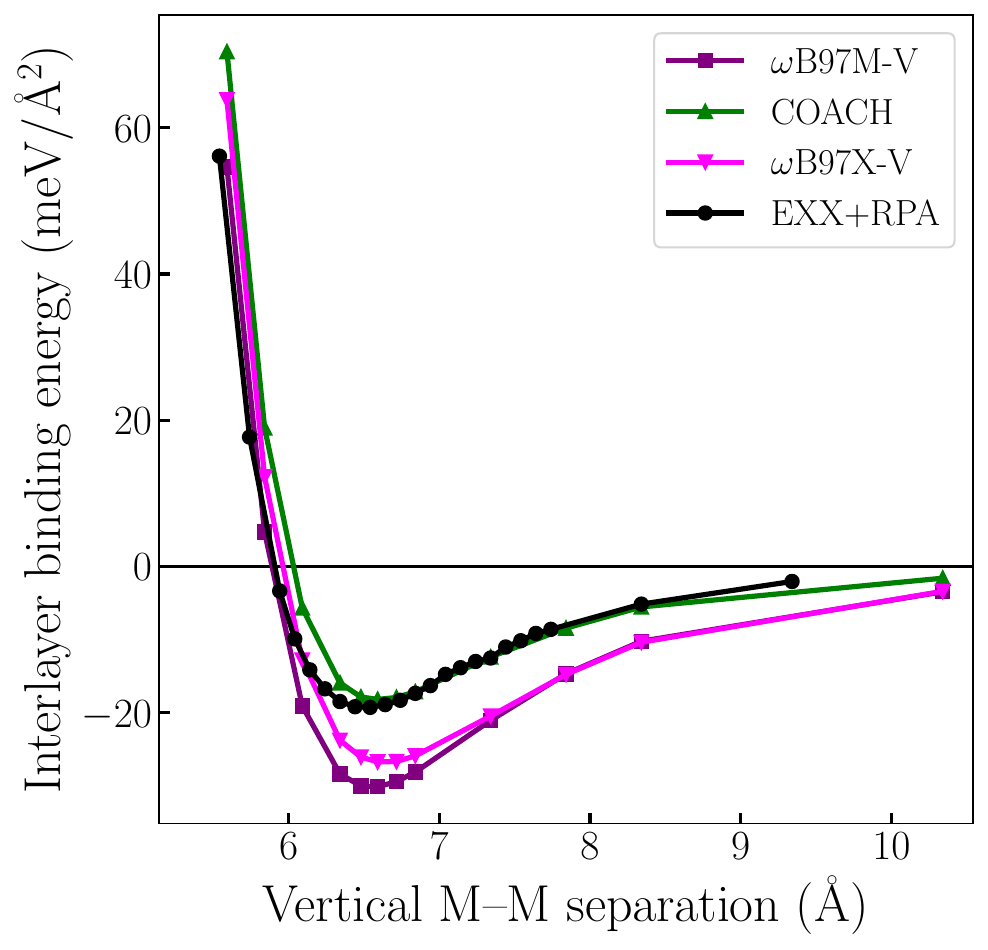}
    \caption{Interlayer binding energy for WSe$_2$ bilayer as a function of the interlayer separation.}
    \label{fig: WSe2 interlayer binding energy curve}
\end{figure}

\end{document}